\documentclass[preprintnumbers, floatfix, showkeys, preprintnumbers, letterpaper, twocolumn, superscriptaddress,nofootinbib]{revtex4-2}
\ifdefined\pdftexversion
  \pdfoutput=1
  \usepackage[T1]{fontenc} % Enables \k a (Polish ogonek) under pdfLaTeX.
\fi
\usepackage{graphicx}
\usepackage[expansion=false]{microtype} % Avoid pdfLaTeX expansion of non-scalable T1 fonts.
\usepackage{amsmath}
\usepackage{amssymb}
\usepackage{subfigure}
\usepackage{url}
\usepackage{hyperref}
\usepackage{mathtools}
\usepackage{orcidlink}
\IfFileExists{slashbox.sty}{\usepackage{slashbox}}{} % optional, unused package

\usepackage{xcolor}
\usepackage{color}
\usepackage{mathrsfs}
\usepackage{calrsfs}
\usepackage{amsfonts}
\usepackage{tabularx}

\usepackage{latexsym}
\usepackage{ragged2e}
\usepackage{epsfig}
\usepackage{textcomp}
\usepackage{float}

\usepackage{caption}
\DeclareCaptionJustification{justified}{\leftskip=0pt \rightskip=0pt \parfillskip=0pt plus 1fil}
\definecolor{vividviolet}{rgb}{0.62, 0.0, 1.0}
\definecolor{amaranth}{rgb}{0.9, 0.17, 0.31}
\definecolor{palatinateblue}{rgb}{0.15, 0.23, 0.89}
\definecolor{brightpink}{rgb}{1.0, 0.0, 0.5}
\definecolor{cornflowerblue}{rgb}{0.39, 0.58, 0.93}
\definecolor{deepcarminepink}{rgb}{0.94, 0.19, 0.22}
\definecolor{radicalred}{rgb}{1.0, 0.21, 0.37}

\hypersetup{ linktoc=all,
	colorlinks, linkcolor={palatinateblue},
	citecolor={brightpink}, urlcolor={amaranth}
}

\graphicspath{{Images/}}

\usepackage{graphicx}% Include figure files
\usepackage{dcolumn}% Align table columns on decimal point
\usepackage{bm}% bold math

\usepackage{xcolor}
\DeclareRobustCommand{\blue}[1]{{\color{blue}\ifmmode\else\hypersetup{citecolor=blue,linkcolor=blue,urlcolor=blue}\fi #1}} % Replace with #1 for a clean copy.
\usepackage{booktabs}
\usepackage{array}

\def\be{\begin{equation}}
\def\ee{\end{equation}}
\def\bea{\begin{eqnarray}}
\def\eea{\end{eqnarray}}

\begin{document}

\title{Sign-Switching Dark Energy via Matter-Gravity Coupling}

\author{Hrishikesh Chakrabarty}
\email{hchakrabarty@nuaa.edu.cn}
\affiliation{Center for the Cross-disciplinary Research of Space Science and Quantum-technologies (CROSS-Q), College of Physics, Nanjing University of Aeronautics and Astronautics, 29 Jiangjun Road, Nanjing City, Jiangsu Province 211106, China}

\author{Yen Chin Ong}
\email{ongyenchin@nuaa.edu.cn}
\affiliation{Center for the Cross-disciplinary Research of Space Science and Quantum-technologies (CROSS-Q), College of Physics, Nanjing University of Aeronautics and Astronautics, 29 Jiangjun Road, Nanjing City, Jiangsu Province 211106, China}

\date{\today}

\begin{abstract}
 
We investigate continuous sign-switching dark energy in a theory with non-trivial matter-gravity coupling in the Markov-Mukhanov framework. We introduce two kinds of models: one with a sign change in the running cosmological term in the modified gravity theory, and one in the effective dark-energy density reconstructed in general relativity (GR). The construction in the Markov-Mukhanov framework is based on two assumptions: matter and gravity are non-minimally coupled, and a characteristic sign-switching scale exists at energy densities higher than the present-day matter density.  Within this framework, we introduce three phenomenological models incorporating intermediate-scale corrections around the sign-switching scale. We investigate their cosmological properties, including the effective equation of state, the occurrence of possible singularities, the background expansion history, and the associated cosmographic parameters. We subsequently confront the models with cosmological observations through Bayesian parameter estimation, deriving constraints on the sign-switching scale and examining how well the sharpness of the transition can be constrained. Finally, we assess the observational viability of the proposed models by comparing their performance with that of a baseline $\Lambda$CDM model. We also show that even the occurrence of a sign switch in dark energy can depend on how the field equations of the same gravitational theory are decomposed, raising the question of what sign-switching dark energy means observationally.

\end{abstract}

\maketitle

\section{Introduction} \label{sec1}

The discovery of the late-time accelerated expansion of the Universe, established through observations of distant Type Ia supernovae \cite{SupernovaSearchTeam:1998fmf,SupernovaCosmologyProject:1998vns} and subsequently supported by measurements of the cosmic microwave background (CMB) \cite{WMAP:2003ivt,WMAP:2008lyn,2011ApJS..192...18K,Planck:2013pxb,Planck:2018vyg} and baryon acoustic oscillations (BAO) \cite{SDSS:2005xqv,2dFGRS:2005yhx,2010MNRAS.401.2148P,2010MNRAS.404...60R}, has motivated extensive investigations into the nature of dark energy in the last three decades. The standard model of cosmology, i.e., the $\Lambda$CDM model, provides a remarkably simple and successful description of a wide range of cosmological observations, including late-time accelerated expansion, which is attributed to the cosmological constant $\Lambda$. Despite this observational success, the physical origin of the cosmological constant and its extremely small observed value remain among the major unresolved issues in fundamental physics \cite{Weinberg:2000yb,Carroll:2000fy,Padmanabhan:2002ji,Sahni:1999gb}. In addition, the coincidence between the present-day values of the energy densities of matter and dark energy, known as the coincidence problem, raises the question of whether the latter is truly constant or instead exhibits a dynamical behavior. These considerations have motivated the exploration of alternative descriptions of cosmic acceleration, ranging from dynamical dark-energy scenarios to modifications of the gravitational sector.

Apart from the theoretical challenges associated with the cosmological constant, recent observational developments have renewed interest in dynamical dark energy. In particular, measurements from the Dark Energy Spectroscopic Instrument (DESI) Data Releases 1 and 2 have indicated a preference for a time-dependent dark-energy equation of state when combined with complementary cosmological probes, including Type Ia supernovae and cosmic microwave background (CMB) observations. Depending on the adopted dataset combination and dark-energy parametrization, these analyses report departures from $\Lambda$CDM at a statistical significance of approximately $2-4\sigma$ \cite{DESI:2024mwx,DESI:2025zgx}. Some of the preferred parameter regions also suggest a phantom-like behavior of dark energy at earlier epochs, characterized by $w_{\rm DE}<-1$. Nevertheless, the interpretation of these results remains a subject of debate, as the inferred evolution of the equation of state, including the occurrence of phantom crossing, can depend on the adopted parametrization and the choice of observational datasets \cite{DESI:2025fii,Chakrabarty:2026nnp}. These developments have further motivated investigations of dynamical dark-energy scenarios beyond the standard $\Lambda$CDM framework.

Various theoretical models have been proposed in recent decades to describe the dynamical nature of dark energy. Some of the most widely studied among them are scalar-field models, such as quintessence and phantom dark energy. In these models, cosmic acceleration is driven by a dynamical scalar field with an evolving equation of state \cite{Ratra:1987rm}. More general extensions of these models include $k$-essence scenarios and other non-canonical scalar-field theories that allow for richer dynamical behavior \cite{Armendariz-Picon:2000ulo}. Other examples motivated by high-energy physics can be found in \cite{Kamionkowski:2014zda,Emami:2016mrt}. Additionally, non-trivial configurations of perfect fluids have also been modeled to mimic dynamical dark energy behavior \cite{Kamenshchik:2001cp}. Interacting dark-energy models, in which dark energy exchanges energy with dark matter, offer another possibility for modifying the late-time expansion history and have been investigated in the context of recent cosmological tensions \cite{Li:2025owk,Li:2026xaz}. Modifications of the gravitational sector can also give rise to an effective dark-energy component without requiring an additional matter field. Examples include constructions with the scalar curvature $f({R})$ \cite{Sotiriou:2008rp}, torsion $f({T})$ \cite{Bengochea:2008gz} and non-metricity $f({Q})$ \cite{BeltranJimenez:2018vdo}. 

Within this broader landscape, sign-switching dark-energy models in which the dark-energy density or cosmological contribution changes sign during the evolution of the Universe have gained significant attention recently. In these models, the dark-energy contribution evolves from negative values in the past to positive values today, often described as an ``anti-de Sitter (AdS)-to-de Sitter (dS) transition'' at a redshift $z_\dagger$. However, this terminology is not meant to be taken literally, as it only refers to the sign of the dark-energy contribution, instead of the full matter-filled spacetime being either AdS or dS. Early BAO-based diagnostics motivated a dynamically screened dark-energy contribution \cite{Sahni2014}; the ``graduated dark energy'' framework subsequently provided a concrete phenomenological realization of a spontaneous sign change \cite{Akarsu2019gDE,Acquaviva2021}. The possibility of a negative cosmological constant is theoretically well motivated, as it arises naturally in frameworks such as string theory, supergravity, and the AdS/CFT correspondence \cite{Maldacena:1997re,Wang:2026kbg,Chakraborty:2025yuo,Wang:2025dtk,Demirtas:2021ote,Antonini:2022fna}. Additionally, the formulation of quantum field theories and the construction of consistent vacuum solutions in a de Sitter background remain challenging \cite{Obied:2018sgi,Maldacena:2000mw,Kachru:2003aw}. These considerations provide ample motivation for exploring cosmological scenarios in which the Universe undergoes sign-switching at intermediate redshifts. 

In constant-$G_N$ models, where $G_N$ refers to the gravitational (Newton) constant, a sign-switching mechanism can leave the early-Universe evolution largely unaffected if the dark-energy term is subdominant at those epochs while producing potentially significant phenomenological effects around the transition scale. A particularly simple sign-switching dark energy model is the $\Lambda_s$CDM model, in which the cosmological constant term is modeled using a signum function and the transition happens abruptly \cite{Akarsu:2021fol,Akarsu:2022typ,Akarsu:2024eoo,Akarsu:2024qsi,Paraskevas:2024ytz,Akarsu:2023mfb,Escamilla:2025imi,Akarsu:2025dmj,Akarsu:2025nns,Ghafari:2025eql,Yadav:2025vpx,Akarsu:2025ijk,Souza:2024qwd}. It has been shown that this model can alleviate $H_0$ and $S_8$ tensions \cite{Akarsu:2023mfb}. Other possible mechanisms include varying generalized horizon entropy \cite{DiGennaro:2022ykp}, interacting dark energy model \cite{2609.38422}, and interacting multiple dark-energy fluids \cite{Ong2023LV}. However, an abrupt sign flip is associated with undesirable sudden singularities at the transition redshift \cite{Barrow:2004xh,Akarsu:2025gwi}, which motivates regularizing the transition rather than treating the discontinuous ansatz as a literal description of the spacetime. To circumvent this issue, one would prefer a simple continuous mechanism. Such models have been constructed and tested with current observational data, and some of the major ones include a ladder-like transition L$\Lambda$CDM, the smooth-step function model SSCDM, and the interpolating error-function-based model ECDM \cite{Bouhmadi-Lopez:2025ggl,Bouhmadi-Lopez:2025spo}. These scenarios have been further explored through fits to recent observations, cosmographic and perturbation analyses, full CMB likelihoods, and scalar-field reconstructions \cite{Ibarra2026,Bouhmadi2026,Chiang2026,Adil2026}. In such smooth transition models, the dark energy equation of state can diverge at the transition redshift while the total equation of state of the Universe remains well-behaved. Such a pole need not represent a spacetime singularity. For a separately conserved perfect fluid undergoing an isolated sign change of its density, a pole in its equation-of-state parameter is unavoidable under the assumptions of Ref.~\cite{Ozulker2022}. However, this ``pole theorem'' need not apply to an exchanging vacuum-like term \cite{Ong2023LV}.

In this article, we implement the sign-switching mechanism in a wider class of theories with non-trivial matter-gravity coupling. Our construction is based on the Markov--Mukhanov mechanism \cite{Markov:1985py} that generalizes the Einstein-Hilbert action to include a non-trivial scalar coupling that depends only on the energy density of the matter sector. The variation of this effective action results in a modified Einstein equation, the right-hand side of which contains running gravitational and cosmological constant terms which also depend on the energy density. The scalar coupling and these two running constants are interrelated, and they are fixed once the coupling and its normalization are specified. We prescribe a simple sign-switching function either for the running cosmological term or for the effective dark-energy density obtained by rewriting the Friedmann equation in constant-$G_N$ GR. This yields three models with distinct expansion histories. We show that the sign-switching nature of this dark energy term can be understood as effective corrections at intermediate scales to the $\Lambda$CDM limit of the Markov--Mukhanov prescription. After a careful examination of the phenomenology of the models, we constrain their cosmological parameters using complementary combinations of BAO, CMB, cosmic chronometer, and Type Ia supernova data. We find that the uncalibrated supernova compilations in combination with other datasets yield results consistent with $\Lambda$CDM, while the SH0ES-calibrated analysis favors a non-zero transition parameter for the models. Interestingly, the calibrated analysis also raises the inferred Hubble constant to $H_0 \simeq 71.1\ {\rm km/s/Mpc}$ for one of the models, providing a notable, though partial, alleviation of the Hubble tension.

The Markov--Mukhanov mechanism has been applied to various contexts in the past. For example, it has been shown that a period of accelerated expansion can be realized in this framework with an asymptotic-safety-inspired running gravitational constant \cite{Zholdasbek:2024pxi} and generic ultraviolet corrections to the matter-gravity coupling \cite{Chakrabarty:2025gha}. It has also been applied in the context of the late-time Universe as a natural dynamical dark energy model that arises from its $\Lambda$CDM limit \cite{Chakrabarty:2026nnp} and has been used to alleviate the $\sigma_8$ tension \cite{Zhumabek:2024tvp}. Other applications include a dynamical collapse scenario and associated black hole phenomenology \cite{Bonanno:2023rzk,Urmanov:2025nou,Abilmazhinova:2026cog}.

The rest of the paper is organized as follows: in Sec.~\ref{sec2}, we introduce the Markov--Mukhanov formalism and describe its main equations including the cosmological equations. In Sec.~\ref{sec3}, we construct three sign-switching models of dark energy in the Markov--Mukhanov framework. In Sec.~\ref{sec4}, we confront these three models with cosmological observations through Bayesian parameter estimation. Finally, in Sec.~\ref{sec5}, we draw our conclusions and summarize the phenomenology and observational consequences of these models. Throughout the paper, we use units with $\hbar = c = 1$ unless otherwise specified, and use the mostly positive metric signature.

\section{Markov--Mukhanov model and matter-gravity coupling} \label{sec2}

\subsection{Basic formalism}

We start with the action for the Markov--Mukhanov model \cite{Markov:1985py}
\begin{align}
    S = \int d^4x\sqrt{-g}\left( \frac{R}{8\pi G_N} + 2\chi(\varepsilon)\mathcal{L}_m \right),
\end{align}
where $R$ is the Ricci scalar, $\mathcal{L}_m=-\varepsilon$ is the on-shell perfect-fluid matter Lagrangian and $\chi(\varepsilon)$ is the non-minimal coupling function that depends only on the energy density $\varepsilon$ \cite{Markov:1985py}. Variation of this action leads to a modified Einstein equation
\begin{align}\label{eq-efe}
    R_{\mu\nu} - \frac{1}{2}g_{\mu\nu}R  = 8\pi G_N \tilde{T}_{\mu\nu},
\end{align}
where $\tilde{T}_{\mu\nu}$ is the effective stress-energy tensor given by
\begin{align}\label{eq-tmunueff}
\tilde{T}_{\mu\nu} = \left( \varepsilon \chi \right)_{,\varepsilon}T_{\mu\nu} + \varepsilon^2 \chi_{,\varepsilon}g_{\mu\nu},
\end{align}
in which
\begin{align}
    T_{\mu\nu} = (\varepsilon + P)u_\mu u_\nu + P g_{\mu\nu},
\end{align}
is the ordinary stress-energy tensor of a barotropic perfect fluid, with $u^\mu$ being the four-velocity, while $\varepsilon$ and $P$ are its energy density and pressure, respectively. The effective stress-energy tensor needs to be conserved by virtue of the Bianchi identities, i.e.,
\begin{align}\label{eq-ce}
    \nabla_\mu \tilde{T}^\mu_\nu = 0. 
\end{align}
Projecting the conservation equation along the four-velocity field $u_\mu$ leads to the continuity equation for the effective energy density
\begin{align}
\nabla_\mu (\tilde{\varepsilon}u^\mu) + \tilde{P}\nabla_\mu u^\mu = 0.    
\end{align}
Here $\tilde{\varepsilon}$ and $\tilde{P}$ are the effective energy density and pressure, respectively, and can be written in terms of the classical quantities as
\begin{align}
    \tilde{\varepsilon} &= \chi \varepsilon, \\
    \tilde{P} &= (\chi \varepsilon)_{,\varepsilon}P + \varepsilon^2\chi_{,\varepsilon}.
\end{align}
The Markov--Mukhanov model can be interpreted as a model with variable Newton and cosmological constants, which can be written as functions of the energy density
\begin{align}\label{eq-gl}
    G(\varepsilon) &= G_N(\chi\varepsilon)_{,\varepsilon}, \\
    \Lambda(\varepsilon) &= -8\pi G_N \varepsilon^2 \chi_{,\varepsilon}.
\end{align}
These three functions are related. Specifying $\chi$ fixes $G$ and $\Lambda$; specifying either running quantity fixes the coupling up to an integration constant, which must be fixed by an appropriate normalization.

Two special or limiting cases for the choice of the coupling $\chi(\varepsilon)$ are as follows:
\begin{itemize}
    \item[(a)] GR limit without a cosmological constant: For $\chi(\varepsilon) = 1$, we obtain
    \begin{align}
        &G(\varepsilon) = G_N, \\
        &\Lambda(\varepsilon) = 0,
    \end{align}
    i.e., we recover standard GR without an induced cosmological term. This means that ordinary dust or radiation alone does not accelerate the expansion.
    \item[(b)] Cosmological constant limit: Choosing $\chi(\varepsilon) = 1 + C/\varepsilon$, where $C$ is a constant, we obtain
    \begin{align}
        &G(\varepsilon) = G_N, \\
        &\Lambda(\varepsilon) = \text{const.},
    \end{align}
\end{itemize}

\subsection{Background cosmology}

To apply the Markov--Mukhanov formalism to cosmology, we assume a flat Friedmann-Robertson-Walker background given by the metric
\begin{align}
    ds^2 = -dt^2 + a(t)^2 (dr^2 + r^2d\Omega^2),
\end{align}
where $a(t)$ is the scale factor of the Universe and $d\Omega^2 = d\theta^2+\sin^2\theta\,d\phi^2$ is the usual spherical part of the metric. In this background, we can use the modified Einstein field equation of the Markov--Mukhanov framework to write the two Friedmann equations. They are given by
\begin{align}
    H^2 &= \frac{8\pi G_N}{3}\varepsilon\chi = \frac{8\pi G(\varepsilon)}{3}\varepsilon + \frac{1}{3}\Lambda(\varepsilon), \label{eq-fea} \\
    \frac{\ddot{a}}{a} &= -\frac{4\pi G_N}{3}\left[(\varepsilon+3P)\chi + 3\varepsilon\chi_{,\varepsilon}(\varepsilon+P)\right] \label{eq-feb}
\end{align}
Here $H = \dot{a}/a$ is the Hubble parameter. The evolution equation of the effective energy density can also be easily obtained from the $\nu = 0$ component of the conservation equation \eqref{eq-ce}
\begin{align}\label{eq:cons}
    \dot{\tilde{\varepsilon}} &+ 3H(\tilde{\varepsilon}+\tilde{P}) = \nonumber  \\
    &(\varepsilon\chi)_{,\varepsilon}\left[ \dot{\varepsilon} + 3H(\varepsilon+P) \right] = 0.
\end{align}
One can see that the conservation of the effective energy density implies conservation of the classical density wherever $(\varepsilon\chi)_{,\varepsilon}\neq0$.

We will assume a constant equation of state for the classical fluid given by $P = w\varepsilon$, where $w\in(-1,1)$ is the equation-of-state parameter. The effective equation of state is given by $\tilde{P} = \tilde{w}\tilde{\varepsilon}$ and the effective equation of state parameter $\tilde{w}$ simplifies to 
\begin{align}
    \tilde{w} = w + (1+w)\frac{\varepsilon\chi_{,\varepsilon}}{\chi}.
\end{align}
On the other hand, the equation of state of the induced running cosmological constant $\Lambda(\varepsilon)$ is $w_{\Lambda} =-1$ wherever $\varepsilon_\Lambda\neq0$ (the ratio is undefined at a zero of $\varepsilon_\Lambda$) since we can identify $\varepsilon_\Lambda = -\varepsilon^2\chi_{,\varepsilon}$ and $P_\Lambda = \varepsilon^2\chi_{,\varepsilon}$ from Eqs.~\eqref{eq-fea} and \eqref{eq-feb}.

\section{Sign-switching dark energy from matter-gravity coupling}\label{sec3}

The simplest form of a continuous sign-switching dark energy component can be written with the help of a function $f(\varepsilon)$ as follows
\begin{align}\label{eq-defunction}
    f(\varepsilon) = l \left[\frac{1-(\varepsilon/\varepsilon_c)^2}{1+(\varepsilon/\varepsilon_c)^2}\right],
\end{align}
where $l>0$ is the asymptotic amplitude (it has the physical dimension of energy density) and $\varepsilon_c>0$ is the density scale of the sign change. It is easy to see that at low energies $\varepsilon\to0$, i.e., in the late Universe, the dark energy density approaches $l$ and similarly, at high densities $\varepsilon\to\infty$ or in the early Universe, $f(\varepsilon)$ approaches $-l$. In what follows, we will use the above functional form to define the dark energy component, model three different scenarios and derive the corresponding Markov--Mukhanov matter-gravity coupling, the form of the running Newton constant (where applicable) and other cosmologically relevant quantities.

\subsection{Model I}\label{model1}

\begin{figure*}[]
   \begin{center}
        \includegraphics[width=5.5cm]{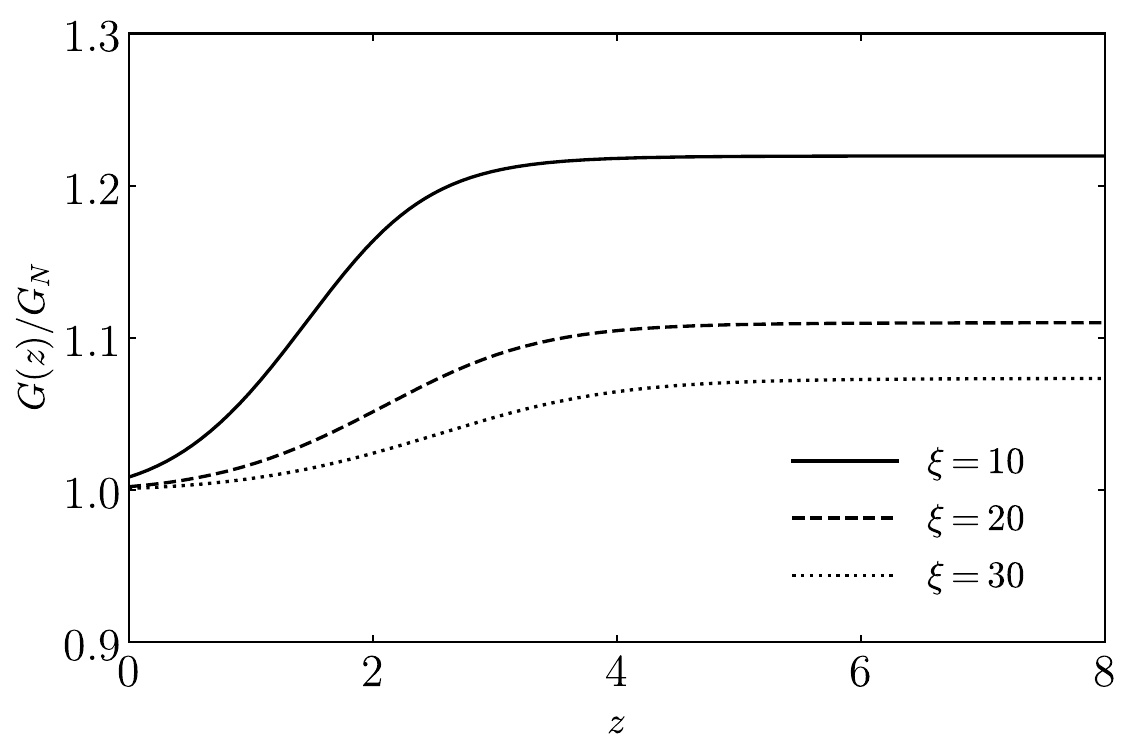}
        \includegraphics[width=5.5cm]{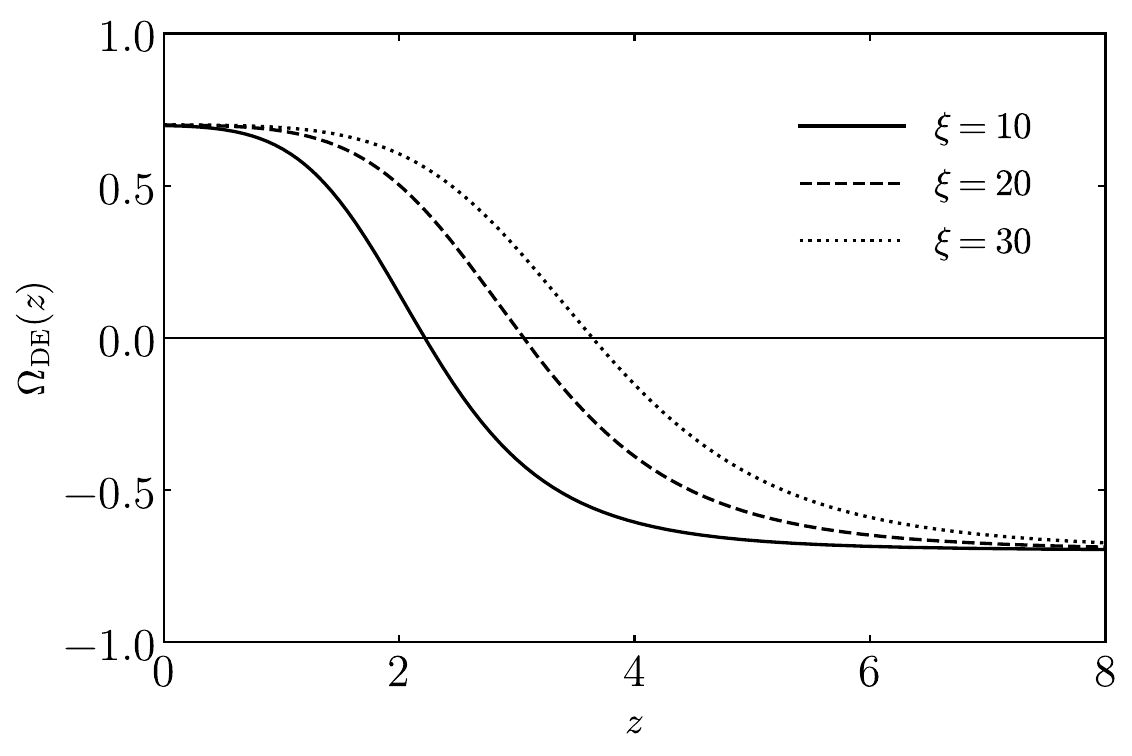}
        \includegraphics[width=5.5cm]{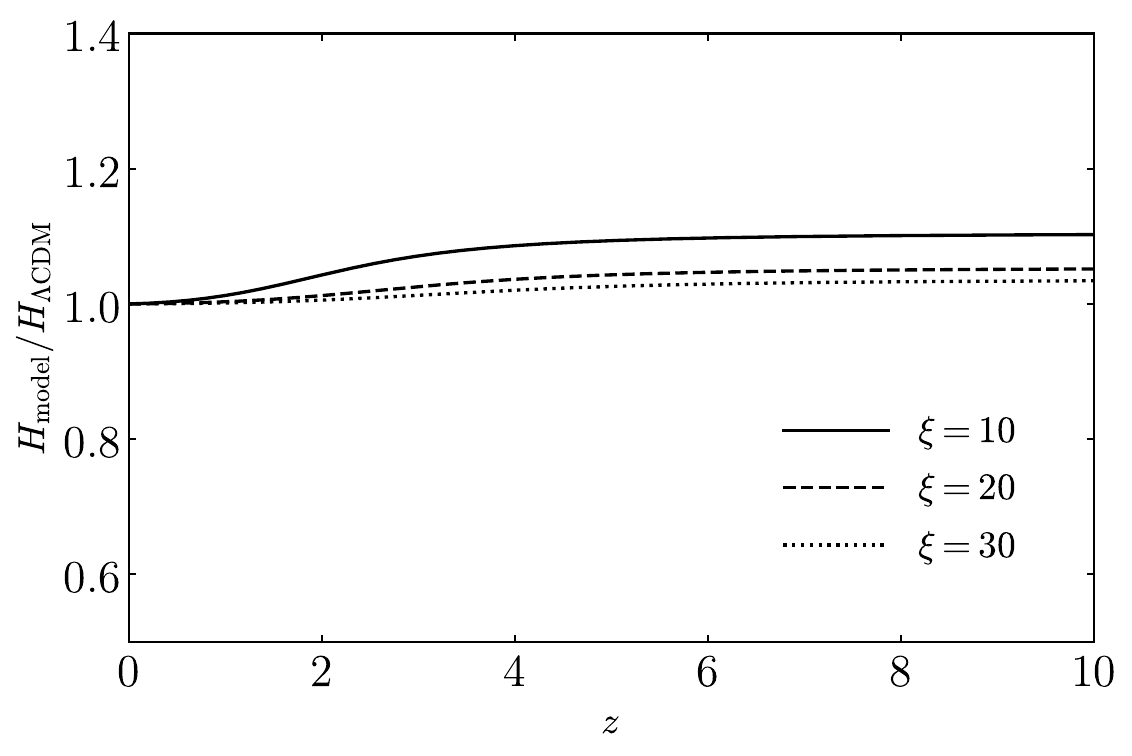}
  \end{center}
    \caption{$G(z)/G_N$, $\Omega_{\rm DE}(z)$ and the normalized Hubble rate $ H_{\rm model}/H_{\Lambda CDM}$ for Model I as functions of redshift $z$. Here we have assumed $\Omega_m = 0.3$. }\label{fig-model1a}
\end{figure*}

\begin{figure*}[]
   \begin{center}
        \includegraphics[width=8cm]{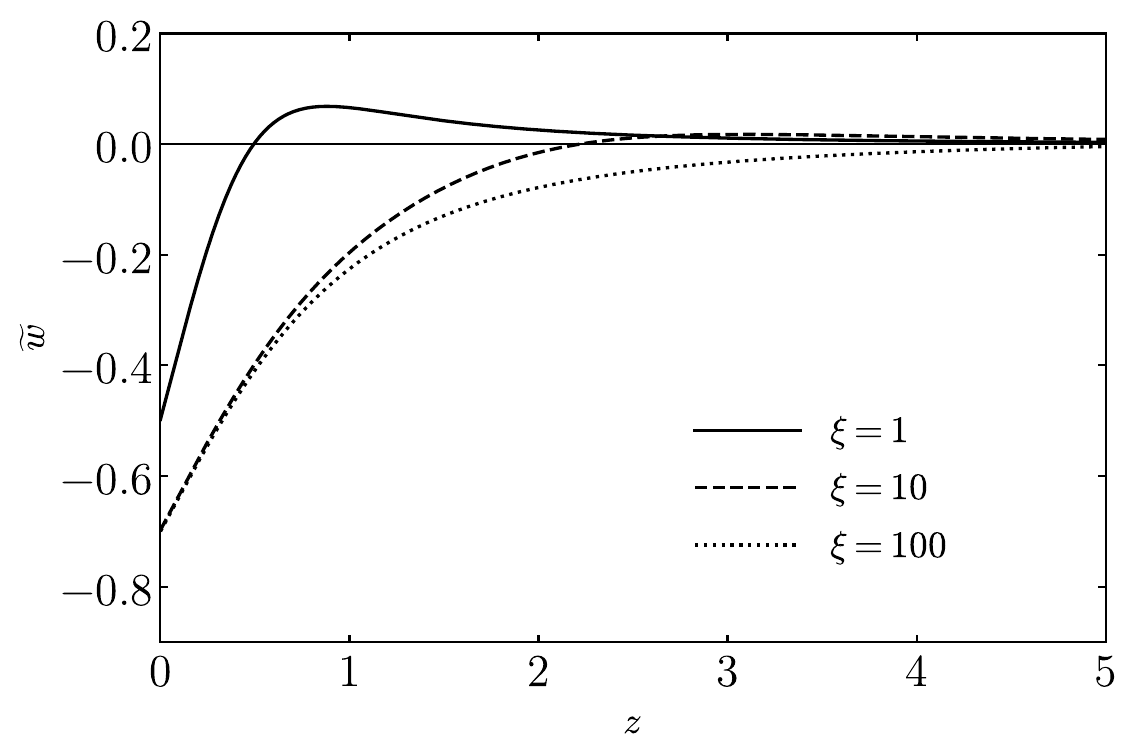}
        \includegraphics[width=8cm]{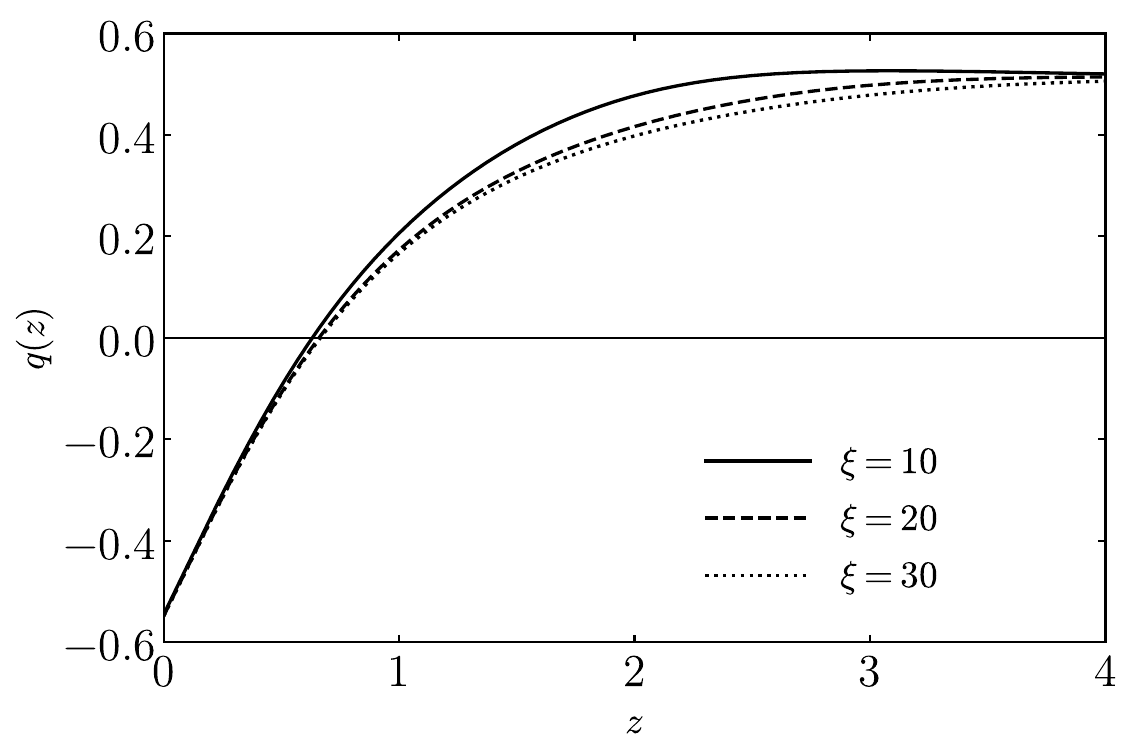}
  \end{center}
    \caption{Effective equation of state $\tilde{w}(z)$ (left) and the deceleration parameter $q(z)$ (right) for Model I as functions of redshift $z$. Here we have assumed $\Omega_m = 0.3$.}\label{fig-model1b}
\end{figure*}

In Model I we prescribe $\Lambda_{\rm I}=8\pi G_N f(\varepsilon)$ in the original Markov--Mukhanov decomposition. Integrating Eq.~\eqref{eq-gl} and choosing the constant part of $\chi$ to be unity (so that the $\varepsilon_c\to\infty$ limit recovers GR) gives the coupling as
\begin{align}
    \chi(\varepsilon) &= 1 + \frac{l}{\varepsilon}+ \frac{2l}{\varepsilon_c}\arctan\left(\frac{\varepsilon}{\varepsilon_c}\right) \nonumber\\
    &=1 + \frac{l}{\varepsilon}\left[ 1 + 2\frac{\varepsilon}{\varepsilon_c}\arctan\left(\frac{\varepsilon}{\varepsilon_c}\right) \right],
\end{align}
where $l$ determines the asymptotic magnitude of the running cosmological term, and $\varepsilon_c$ is the scale at which this term switches sign. We can see from the form of the coupling that a sign-switching dark energy component can be explained by an additional correction term to the $\Lambda$CDM limit of the Markov--Mukhanov formalism, arising from an underlying theory responsible for the sign-switching mechanism at scales higher than today's dark energy density. One can also see that the $\Lambda$CDM limit is recovered as $\varepsilon_c \to \infty$. This coupling leads to the following running Newton constant
\begin{align}
    \frac{G(\varepsilon)}{G_N} = 1+\frac{2l}{\varepsilon_c}\left[ \frac{\varepsilon/\varepsilon_c}{1+\left(\varepsilon/\varepsilon_c\right)^2} + \arctan\left(\frac{\varepsilon}{\varepsilon_c}\right)\right]. 
\end{align}
For large $\varepsilon_c$, one recovers $G(\varepsilon)\to G_N$. For completeness, the running cosmological constant in this model is
\begin{align}\label{eq-l1}
    \Lambda_{\rm I}(\varepsilon) = 8\pi G_N l \left[\frac{1-(\varepsilon/\varepsilon_c)^2}{1+(\varepsilon/\varepsilon_c)^2}\right].
\end{align}

For simplicity, let us consider a universe with only matter ($\varepsilon = \varepsilon_m$) as its constituent. There will be an induced dark energy component of the form \eqref{eq-l1} as a result of the non-minimal matter-gravity coupling. Solving the conservation equation for dust-like matter with $w = 0$, we obtain
\begin{align}
    \varepsilon = \varepsilon_m = \varepsilon_0\chi_0\Omega_m(1+z)^3,
\end{align}
where $\varepsilon_0\chi_0$ is the effective density of the universe today (the critical density), $\Omega_m$ is the matter density parameter today, and $z=1/a-1$ is the redshift. We assume the scale factor of the universe today is $a=1$. Now we can write the Friedmann equation in a dimensionless manner as a function of the redshift. It is given by
\begin{align}
    \frac{H^2}{H_0^2} = \frac{G(z)}{G_N}\Omega_m(1+z)^3+\Omega_{\rm DE}(z),
\end{align}
where
\begin{align}
    \frac{G(z)}{G_N} = 1&+\frac{2\Lambda_0}{\xi}\Bigg[ \frac{\Omega_m(1+z)^3/\xi}{1+\left[\Omega_m(1+z)^3/\xi\right]^2} \\
    &+\arctan\left[\Omega_m(1+z)^3/\xi\right] \Bigg],
\end{align}
and 
\begin{align}
    \Omega_{\rm DE}(z) = \Lambda_0 \left[ \frac{1-(\Omega_m(1+z)^3/\xi)^2}{1+(\Omega_m(1+z)^3/\xi)^2} \right].
\end{align}
In the above expressions, we use the following definitions
\begin{align}
    &\Lambda_0 = \frac{l}{\varepsilon_0\chi_0}, \\
    &\xi = \frac{\varepsilon_c}{\varepsilon_0\chi_0}. 
\end{align}
Note that both of these parameters are dimensionless. We can fix one of these parameters, i.e., $\Lambda_0$, by imposing the normalization condition $H=H_0$ at $a = 1$ or $z =0$. This gives
\begin{align}
    \Lambda_0 = \frac{1-\Omega_m}{1+2(\Omega_m/\xi)\arctan(\Omega_m/\xi)}.
\end{align}
Evidently, this model reduces to $\Lambda$CDM when $\varepsilon_c$ or equivalently $\xi \rightarrow \infty$. 

The dark energy equation of state $w_{\rm DE}=P_{\rm DE}/\varepsilon_{\rm DE}$ in this decomposition is $-1$ wherever $\varepsilon_{\rm DE}\neq0$. At the transition it is undefined, but its limiting value is $-1$. The total effective equation of state $\tilde w$ evolves continuously and does not cross the phantom divide for $l>0$ and $\varepsilon_c>0$.

It is crucial to note that the sign change in Eq.~\eqref{eq-l1} is \emph{not} a sign change of the dark-energy density inferred by an observer assuming constant-$G_N$ GR and the same conserved matter density. Indeed, writing 
\begin{equation}
F(\varepsilon):=\varepsilon\chi(\varepsilon), \qquad \text{and}\qquad x:=\varepsilon/\varepsilon_c, 
\end{equation}
the reconstructed GR-density is given by
\begin{align}
\rho_{\rm DE}^{\rm GR} &=\frac{3H^2}{8\pi G_N}-\varepsilon
\nonumber\\
&=F-\varepsilon=l[1+2x\arctan x]>0.
\end{align}
At $x=1$, where $\Lambda_{\rm I}=0$, the reconstructed density is $l(1+\pi/2)$, not zero. The contribution $(G/G_N-1)\varepsilon$ from the running matter coupling compensates for the negative running cosmological term at higher densities. The vacuum-like contribution is not separately conserved. In fact the Bianchi identity gives $\dot\Lambda=-8\pi\varepsilon\dot G$ on the conserved homogeneous matter branch. Accordingly, its equation of state $w_\Lambda=-1$ is not in conflict with the pole theorem for a separately conserved fluid.

In Fig.~\ref{fig-model1a}, we have plotted $G(z)/G_N$, $\Omega_{\rm DE}(z)$ and the normalized Hubble rate $H_{\rm model}(z)/H_{\rm \Lambda CDM}(z)$ for this model as functions of $z$ for different values of $\xi$. As one can see, the running gravitational coupling approaches $G_N$ as $\varepsilon\to0$ (for fixed $\varepsilon_c$), and increases towards $G_N(1+\pi l/\varepsilon_c)$ at high density. In general, the running gravitational coupling, $G(\varepsilon)$, must remain consistent with the constraints on its variation imposed by Big Bang nucleosynthesis (BBN). Since $G(\varepsilon)$ depends on the sign-switching scale $\xi$, these constraints translate into corresponding bounds on $\xi$. The dimensionless sign-switching dark energy function is shown in the middle panel of Fig.~\ref{fig-model1a} and we can see that the transition redshift depends on $\xi$, while the functional shape in $\ln[(1+z)/(1+z_\dagger)]$ is fixed. The right panel shows the normalized Hubble rate which coincides with that of $\Lambda$CDM today and starts to deviate as the redshift $z$ increases. We also plot the effective equation of state $\tilde{w}(z)$ and the deceleration parameter for Model I in Fig.~\ref{fig-model1b}. The effective equation of state does not show any pathological behavior for any value of the sign-switching scale $\xi > 0$ and it approaches that of dust-like matter for $z\to\infty$. The behavior of the deceleration parameter also remains close to that of the $\Lambda$CDM model.

\subsection{Model II}\label{model2}

\begin{figure*}[]
   \begin{center}
        \includegraphics[width=5.5cm]{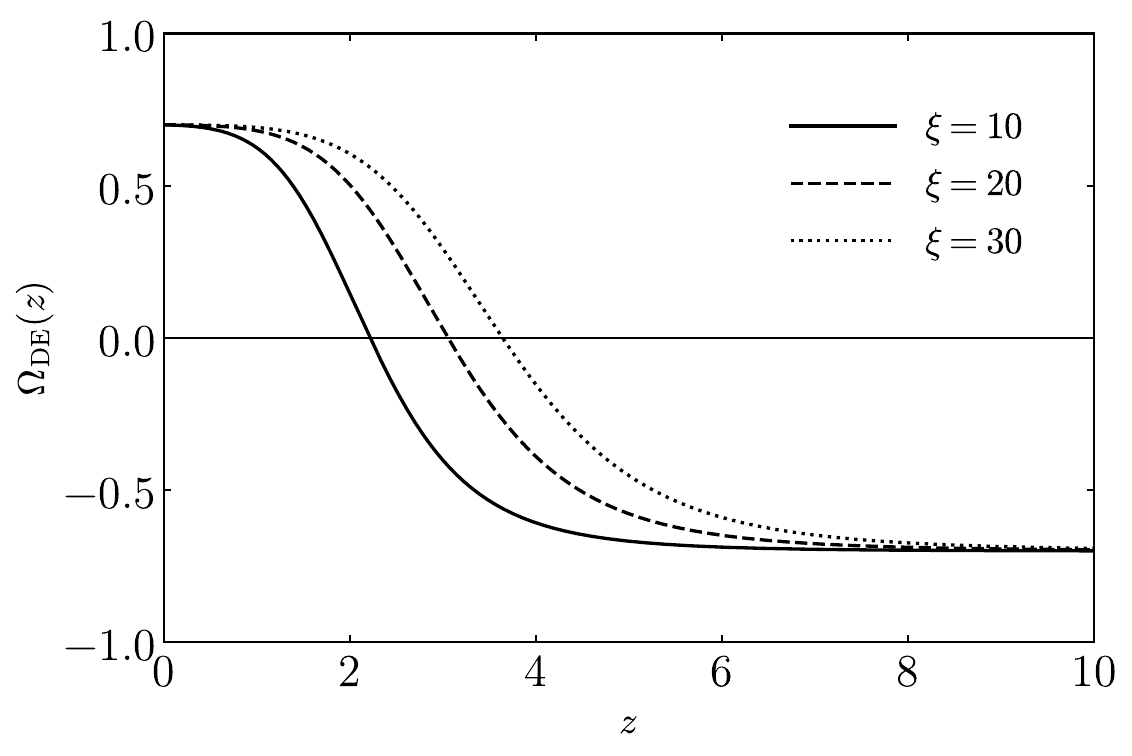}
        \includegraphics[width=5.5cm]{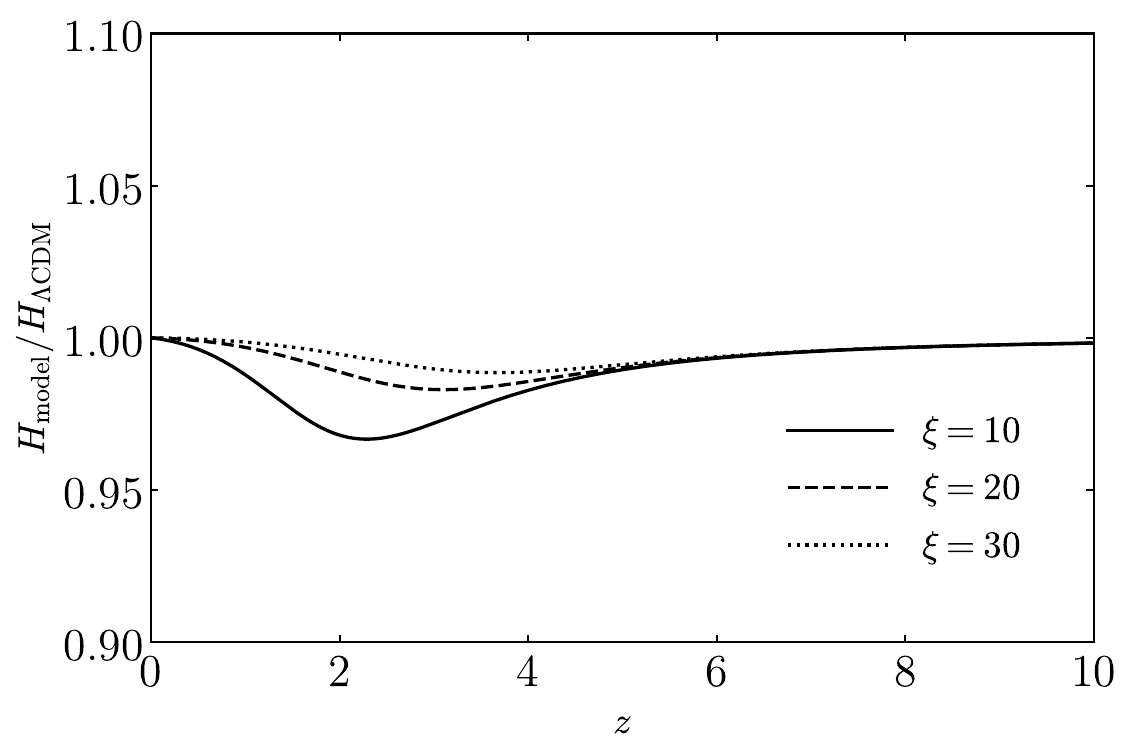}
        \includegraphics[width=5.5cm]{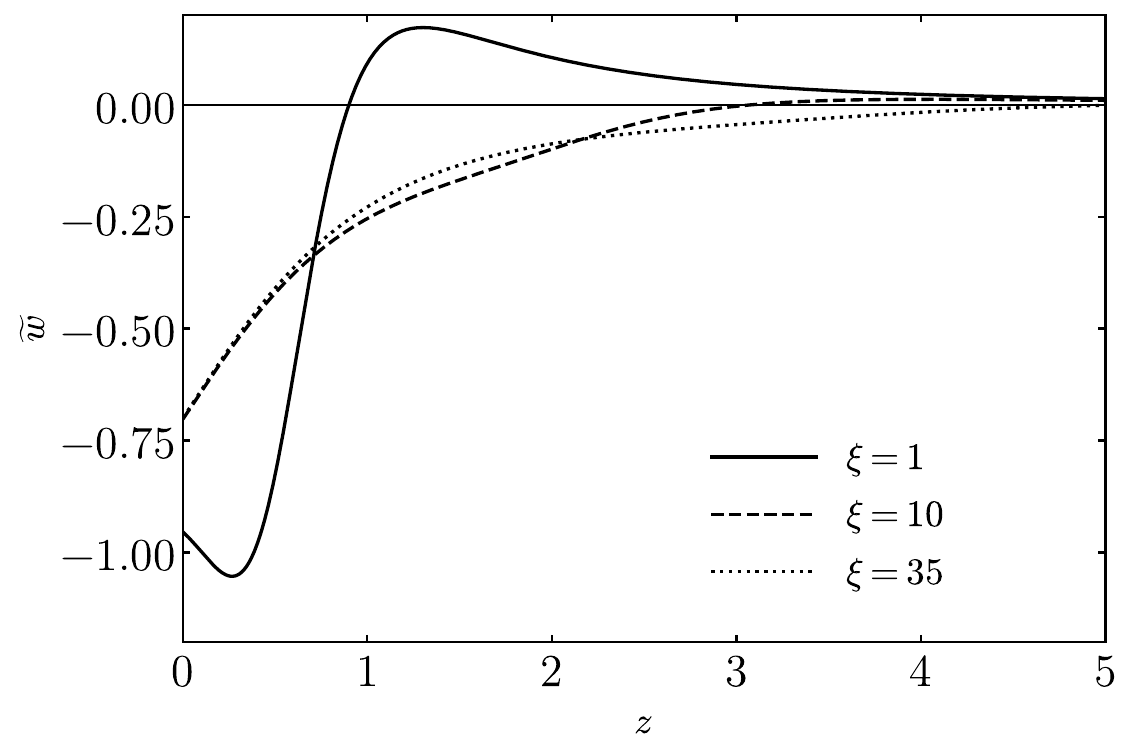}
  \end{center}
    \caption{$\Omega_{\rm DE}(z)$ (left), the normalized Hubble rate $ H_{\rm model}/H_{\Lambda CDM}$ (middle) and the effective equation of state (right) for Model II as functions of redshift $z$. Here we have assumed $\Omega_m = 0.3$.}\label{fig-model2a}
\end{figure*}

\begin{figure*}[]
   \begin{center}
        \includegraphics[width=8cm]{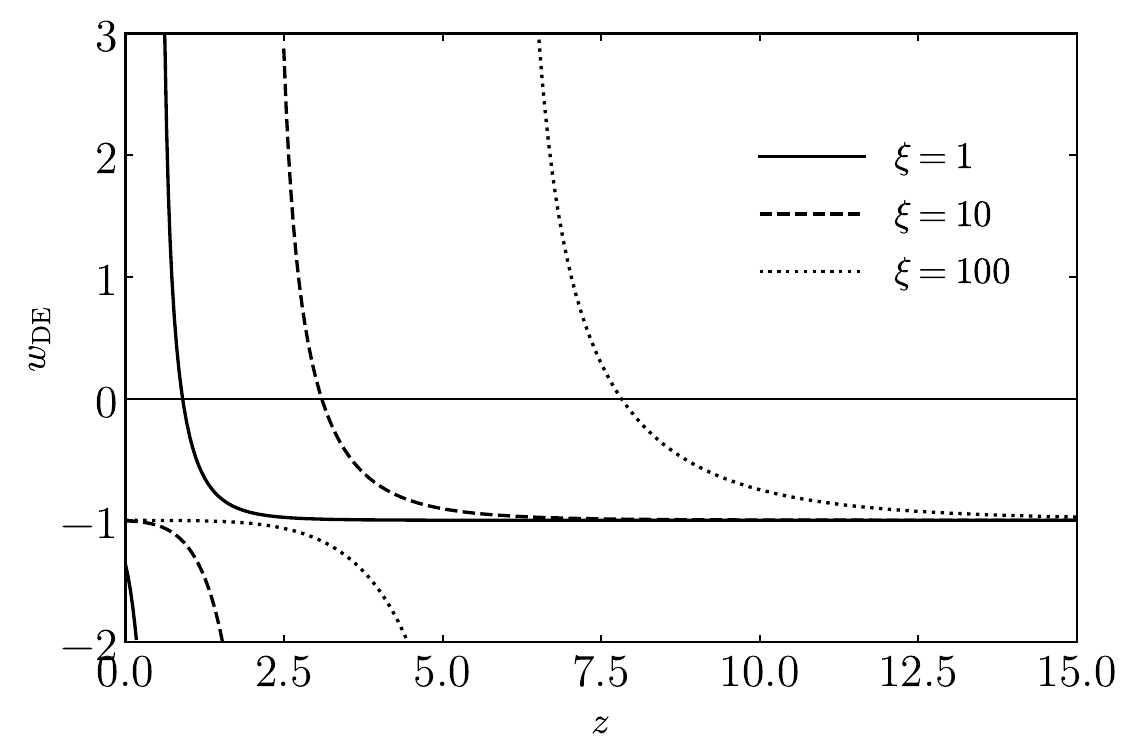}
        \includegraphics[width=8cm]{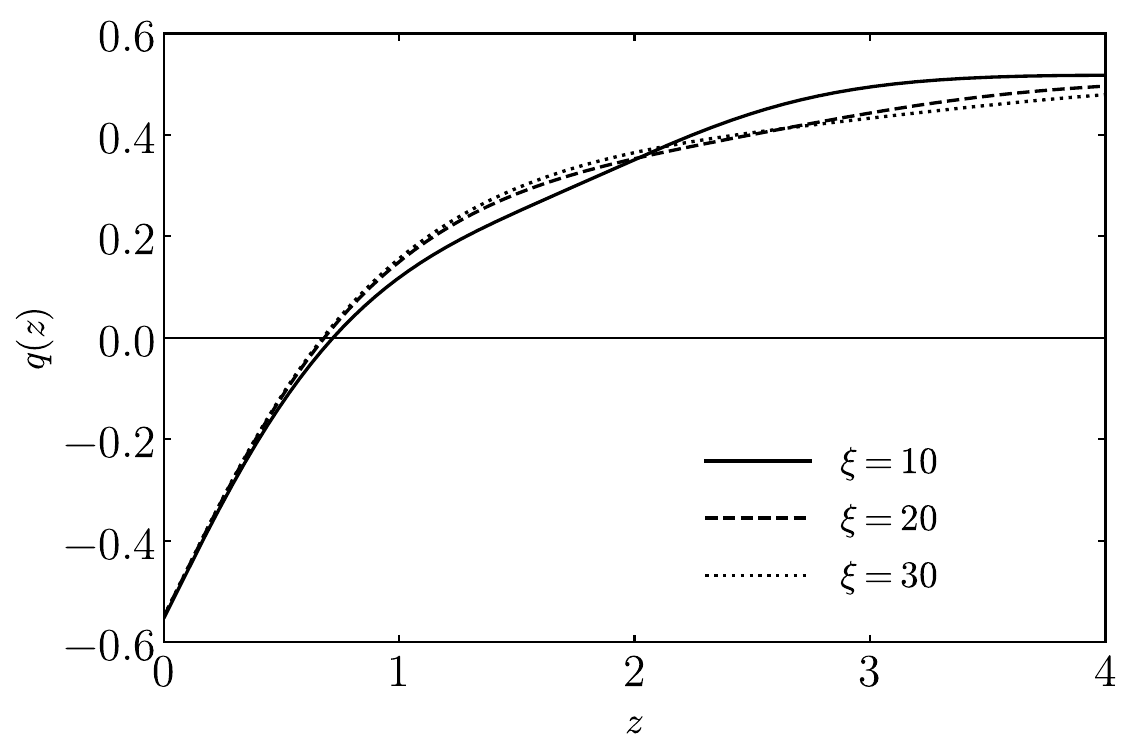}
  \end{center}
    \caption{Dark energy equation of state $w_{\rm DE}(z)$ (left) and deceleration parameter $q(z)$ (right) for Model II as functions of redshift $z$. Here we have assumed $\Omega_m = 0.3$. }\label{fig-model2b}
\end{figure*}

To construct the second model, we rewrite the Markov--Mukhanov Friedmann equation in a constant-$G_N$ effective-fluid decomposition, assigning the scale-dependent correction to the induced dark energy density. This is distinct from the running-$G$ and running-$\Lambda$ decomposition defined in Sec.~\ref{model1}. We express the first Friedmann equation in the following way
\begin{align}\label{eq:FE-2}
    H^2 &= \frac{8\pi G_N}{3}\varepsilon\chi \nonumber\\
    &=\frac{8\pi G_N}{3}[\varepsilon+\varepsilon(\chi-1)] \nonumber\\
    &=\frac{8\pi G_N}{3}\varepsilon + \frac{1}{3}\Lambda_{\rm II}(\varepsilon),
\end{align}
where $\Lambda_{\rm II}(\varepsilon)=8\pi G_N\varepsilon(\chi-1)$ is a notation for the reconstructed density, not to be confused with the vacuum-like term in Eq.~\eqref{eq-gl}. We prescribe $\Lambda_{\rm II}=8\pi G_N f(\varepsilon)$, so that it is the constant-$G_N$ effective dark-energy density that switches sign. 

The running coupling in this model can be written in the following way
\begin{align}
    \chi &= 1 + \frac{l}{\varepsilon} - \frac{2l\varepsilon/\varepsilon_c^2}{1+(\varepsilon/\varepsilon_c)^2} \\
    &=1+\frac{l}{\varepsilon}\left[\frac{1-(\varepsilon/\varepsilon_c)^2}{1+(\varepsilon/\varepsilon_c)^2}\right].
\end{align}
In this model, $l$ determines the asymptotic magnitude of the reconstructed dark energy density, while $\varepsilon_c$ is the energy density at which it switches sign. As in Model I, the $\Lambda$CDM limit is recovered as $\varepsilon_c \to \infty$, with the cosmological constant given by $\Lambda=8\pi G_Nl$. In this effective-fluid decomposition the coefficient of the classical density is $G_N$, but the original Markov--Mukhanov gravitational coupling still runs. The reconstructed dark-energy contribution has a generally non-vacuum-like pressure.

We will again assume a matter-filled universe ($\varepsilon = \varepsilon_m$) and, as a result, we obtain the induced dark energy component that scales with the matter density. The equation of state of this dark energy component is given by 
\begin{align}
    w_{\rm DE} = \frac{\varepsilon\chi_{,\varepsilon}}{\chi-1},
\end{align}
where we identify the pressure of the induced dark energy component from the second Friedmann equation. The ratio $w_{\rm DE}$ diverges at the zero of the induced dark energy density, even though the density and pressure remain finite. The total effective equation of state is regular provided the total effective density is nonzero.

Recall that the total effective energy density is $F(\varepsilon):=\varepsilon\chi(\varepsilon) =\varepsilon+f(\varepsilon)$ in this model. For dust ($P=0$), the effective pressure is entirely attributed to the reconstructed dark energy component. Thus,
\begin{align}
    P_{\rm DE}=\widetilde P
    =\varepsilon F_{,\varepsilon}-F
    =\varepsilon f_{,\varepsilon}-f.
\end{align}
At the sign-switching point $\varepsilon=\varepsilon_c$, the reconstructed dark energy density vanishes but its pressure remains finite, $P_{\rm DE}=-l$. The divergence of $w_{\rm DE}$ is therefore a consequence of the vanishing denominator rather than a divergent pressure. On the other hand, the total effective equation of state satisfies $\widetilde w+1=\varepsilon F_{,\varepsilon}/F$. Provided that $F>0$, it can cross the phantom divide if $F_{,\varepsilon}=1+f_{,\varepsilon}$ changes sign. This is distinct from the pole of $w_{\rm DE}$.

Now we can write the Friedmann equation for this model containing dust-like matter and the induced dark energy component as
\begin{align}
    \frac{H^2}{H_0^2} = \Omega_m(1+z)^3+\Omega_{\rm DE}(z),
\end{align}
where
\begin{align}
    \Omega_{\rm DE}(z) = \Lambda_0\frac{1-(\Omega_m(1+z)^3/\xi)^2}{1+(\Omega_m(1+z)^3/\xi)^2}. 
\end{align}
Here $\Lambda_0 = l/(\varepsilon_0\chi_0)$ and $\xi = \varepsilon_c/(\varepsilon_0\chi_0)$.
We use the normalization condition $H = H_0$ at $z=0$, to find $\Lambda_0$ as
\begin{align}
    \Lambda_0 = (1-\Omega_m)\frac{1+(\Omega_m/\xi)^2}{1-(\Omega_m/\xi)^2}.
\end{align}
In Fig.~\ref{fig-model2a}, we plot the dimensionless dark energy function $\Omega_{\rm DE}(z)$, normalized Hubble rate $H_{\rm model}(z)/H_{\rm \Lambda CDM}(z)$ and the effective equation of state $\tilde{w}(z)$ as functions of redshift for different values of $\xi$. As expected, $\Omega_{\rm DE}(z)$ has the same dependence on $x$ as in Model I (but a different normalization), with $\xi$ setting the transition redshift. On the other hand, one can see from the middle panel of Fig.~\ref{fig-model2a} that the Hubble rate differs significantly from that of Model I. The Hubble rate of Model II approaches that of $\Lambda$CDM as $z\to0$ and $z\to\infty$ and deviates only at intermediate redshifts. The right panel in Fig.~\ref{fig-model2a} shows the behavior of the effective equation of state for Model II. For some values of $\xi$, $\tilde w$ can cross the phantom divide. Such a crossing corresponds to a zero of $(\varepsilon\chi)_{,\varepsilon}$ and must be assessed for physical viability. The pole in $w_{\rm DE}$ in Fig.~\ref{fig-model2b} occurs at $\varepsilon_{\rm DE}=0$ and is not in itself a spacetime singularity, since the total density and pressure can remain finite.

\subsection{Model III}

\begin{figure*}[]
   \begin{center}
        \includegraphics[width=5.5cm]{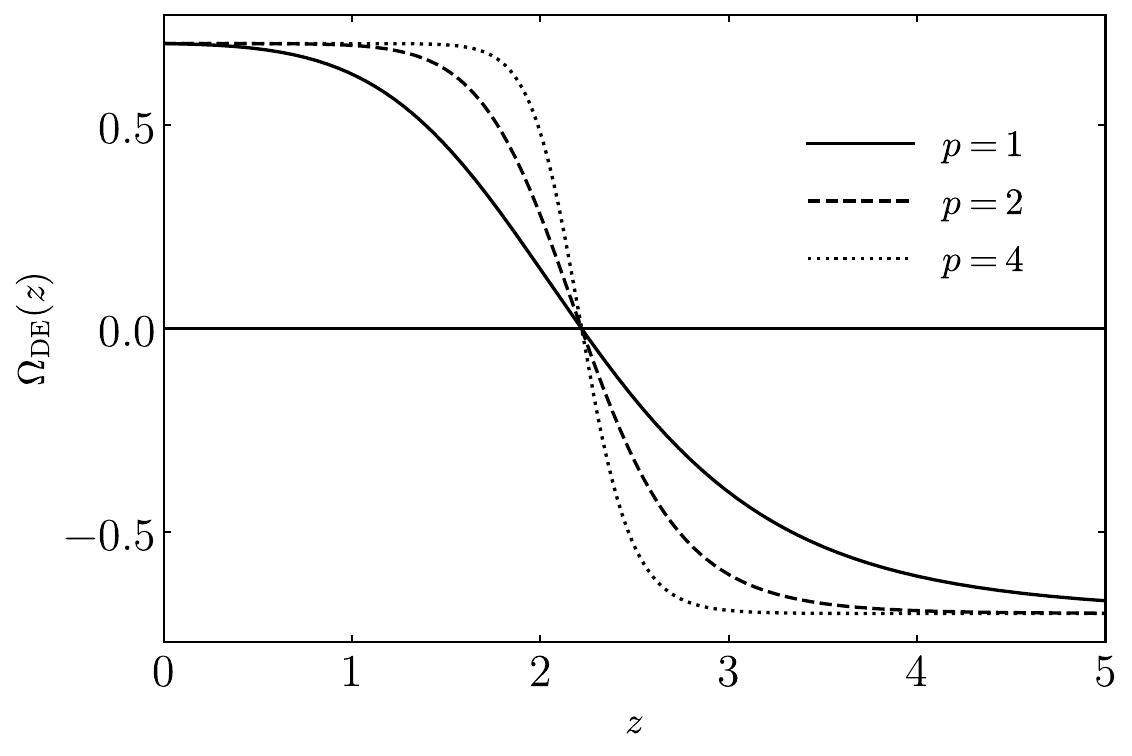}
        \includegraphics[width=5.5cm]{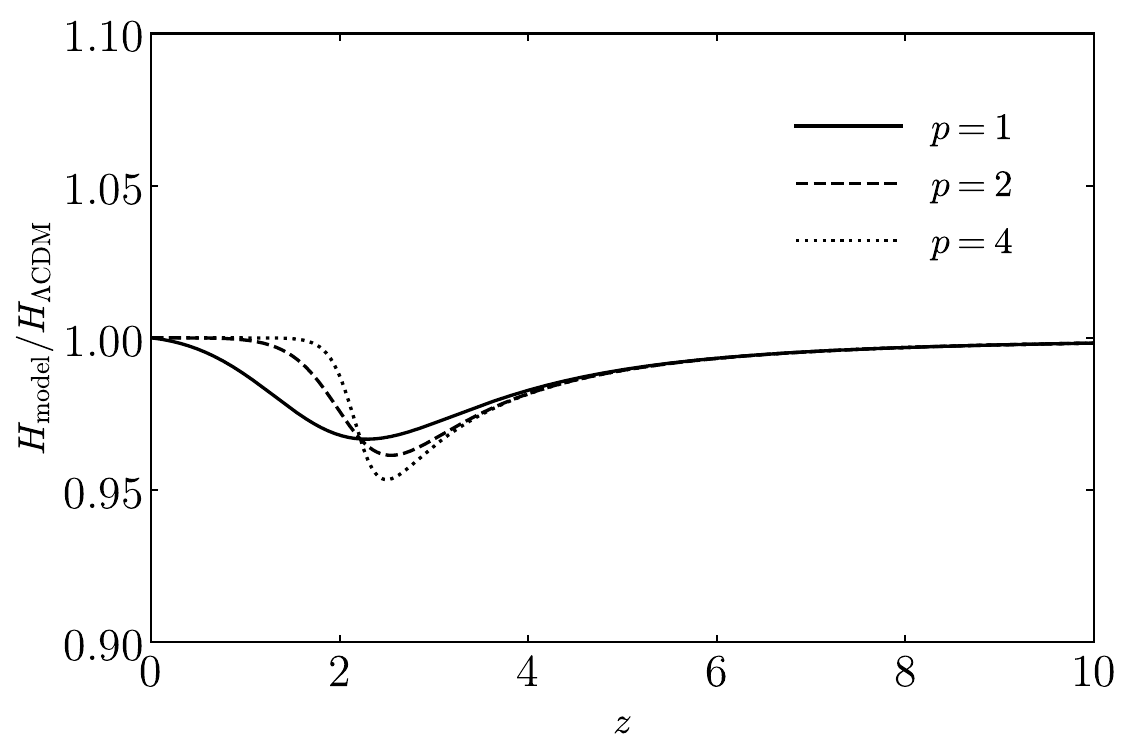}
        \includegraphics[width=5.5cm]{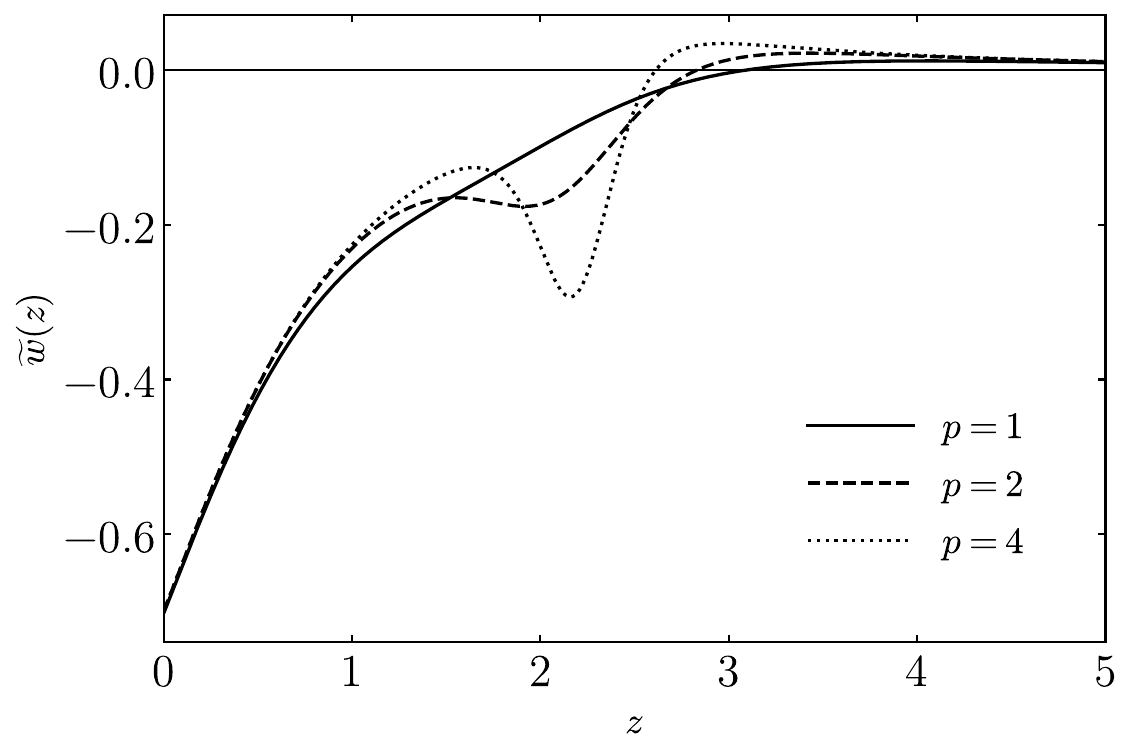}
  \end{center}
    \caption{$\Omega_{\rm DE}(z)$ (left), the normalized Hubble rate $H_{\rm model}/H_{\Lambda CDM}$ (middle) and the effective equation of state (right) for Model III as functions of redshift $z$. Here we have assumed $\Omega_m = 0.3$ and $\xi = 10$.}\label{fig-model3a}
\end{figure*}

To construct the third model, we modify the dark energy density function \eqref{eq-defunction} in the following way
\begin{align}
    f(\varepsilon) =l\left[\frac{1-(\varepsilon/\varepsilon_c)^{2p}}{1+(\varepsilon/\varepsilon_c)^{2p}}\right],
\end{align}
where $p$ controls the sharpness of the transition, with higher values of $p$ making the transition sharper. Similar to the earlier models, $\varepsilon_c$ signifies the scale of transition. This function can also be written in terms of a hyperbolic tangent as
\begin{align}
    f(\varepsilon) = -l \tanh[p\ln(\varepsilon/\varepsilon_c)],
\end{align}
which is numerically more stable for larger values of $p$. The corresponding scale-dependent Markov--Mukhanov coupling in this case becomes
\begin{align}
    \chi(\varepsilon) = 1 + \frac{l}{\varepsilon}\left[\frac{1-(\varepsilon/\varepsilon_c)^{2p}}{1+(\varepsilon/\varepsilon_c)^{2p}}\right].
\end{align}
Model II is recovered for $p=1$.

Assuming a universe containing pressureless matter, we have $\varepsilon = \varepsilon_0\chi_0 \Omega_m(1+z)^3$. We write the Friedmann equation as
\begin{align}
    \frac{H^2}{H_0^2} = \Omega_m(1+z)^3+\Omega_{\rm DE}(z),
\end{align}
with 
\begin{align}
    \Omega_{\rm DE}(z) = \Lambda_0\frac{1-(\Omega_m(1+z)^3/\xi)^{2p}}{1+(\Omega_m(1+z)^3/\xi)^{2p}}.
\end{align}
Utilizing the normalization condition, we express $\Lambda_0$ as
\begin{align}
    \Lambda_0 = (1-\Omega_m)\frac{1+(\Omega_m/\xi)^{2p}}{1-(\Omega_m/\xi)^{2p}}.
\end{align}
In Fig.~\ref{fig-model3a}, we plot the dimensionless dark energy density $\Omega_{\rm DE}(z)$, normalized Hubble rate $H_{\rm model}(z)/H_{\rm \Lambda CDM}(z)$ and the effective equation-of-state parameter. As expected, the additional parameter $p$ now controls the sharpness of the sign-switching with the transition becoming sharper with increasing $p$. In this model, the dip in the normalized Hubble rate also becomes steeper with increasing $p$ as shown in the middle panel of the figure.
For these three plots, we have kept the sign-switching scale $\xi$ fixed at $\xi = 10$. Note that in the parameter estimation procedure in the next section, we use the form of dark energy with the hyperbolic tangent function as it is numerically more stable.

For all three models, the sign-switching redshift of the quantity denoted by $\Omega_{\rm DE}$ in the respective decompositions can be determined by solving the equation 
\begin{align}
    \Omega_{\rm DE}(z) = 0.
\end{align}
For dust, this gives
\begin{align*}
 z_\dagger=\left(\frac{\xi}{\Omega_m}\right)^{1/3}-1,
\end{align*}
and it can be easily generalized to include other matter components.

For Models II and III the original Markov--Mukhanov decomposition can also be evaluated explicitly. With $p=1$ for Model II, one finds
\begin{align}
\frac{G}{G_N}&=1-\frac{4pl}{\varepsilon_c}\frac{x^{2p-1}}{(1+x^{2p})^2},\\
\frac{\Lambda_{\rm MM}}{8\pi G_N}&=l\cdot\frac{1+4px^{2p}-x^{4p}}{(1+x^{2p})^2}.
\end{align}
Thus $\Lambda_{\rm MM}$ is still positive at $x=1$ (equal to $8\pi G_Npl$) and switches sign at the larger density $x=(2p+\sqrt{4p^2+1})^{1/(2p)}$. Even the transition redshift is therefore decomposition dependent. For a positive $l$ and a transition in the past in Models II and III, the dust normalization requires $\xi>\Omega_m$ and $p>0$. The total fluid is regular at the reconstructed-density zero, where $P_{\rm DE}=-pl$ and $\tilde w=-pl/\varepsilon_c$. Positive $G$ at this zero additionally requires $pl<\varepsilon_c$; positivity and $H^2>0$ should be checked along the entire relevant history. We emphasize that a negative $G$ in this decomposition is not by itself a proof of a perturbative ghost instability.

\section{Observational consequences}\label{sec4}

\begin{table}[]
\centering
\begin{tabular}{c|c}
\hline
Parameter  & Prior Range \\ \hline
$H_0$      &       $[40, 100]$      \\
$\Omega_m$ &       $[0.0, 0.5]$      \\
$\alpha$   &        $[0,10]$     \\
$p$        &        $[1,50]$     \\
$M_B$        &        $[-20.5,-18.0]$     \\ \hline
\end{tabular}
\caption{Free parameters and their prior ranges used in our parameter inference procedure.}
\label{tab:prior}
\end{table}

\begin{table*}[]
\begin{tabular}{wl{4cm}wc{2.5cm}wc{2.5cm}wc{2.5cm}wc{2.5cm}wc{2.5cm}}
\hline
Model/Dataset & $H_0$ (km/s/Mpc) & $\Omega_m$ & $\alpha$ & $p$ & $M_B$ \\\hline \hline 
\rule{0pt}{3ex}
\textbf{CC + BAO + CMB + PP } &  &  &  & & \\
\rule{0pt}{3ex} 
$\Lambda$CDM & $68.66\pm0.27$ & $0.298\pm0.003$ & $...$ & $...$ & $...$ \\
\rule{0pt}{3ex} 
Model I & $69.33^{+0.63}_{-0.49}$ & $0.294\pm0.004$ & $<0.012$ & $...$ & $...$ \\
\rule{0pt}{3ex} 
Model II & $68.93\pm0.32$ & $0.299\pm0.003$ & $<0.054$ & $...$ & $...$ \\
\rule{0pt}{3ex}
Model III & $68.90\pm0.32$ & $0.299\pm0.003$ & $<0.079$ & unconstrained & $...$ \\
\\[0.1mm]
\hline
\rule{0pt}{3ex} 
\textbf{CC + BAO + CMB + DD } &  &  &  &  & \\
\rule{0pt}{3ex} 
$\Lambda$CDM & $68.62\pm0.26$ & $0.299\pm0.003$ & $...$ & $...$ & $...$ \\
\rule{0pt}{3ex} 
Model I & $69.24^{+0.60}_{-0.47}$ & $0.295\pm0.004$ & $<0.011$ & $...$ & $...$ \\
\rule{0pt}{3ex} 
Model II & $68.88\pm0.31$ & $0.299\pm0.003$ & $<0.053$ & $...$ & $...$ \\
\rule{0pt}{3ex}
Model III & $68.86\pm0.32$ & $0.300\pm0.003$ & $<0.08$ & unconstrained & $...$ \\
\\[0.1mm]
\hline
\rule{0pt}{3ex} 
\textbf{CC + BAO + CMB + SH0ES } &  &  &  &  &  \\
\rule{0pt}{3ex} 
$\Lambda$CDM & $69.05\pm0.26$ & $0.294\pm0.003$ & $...$ & $...$ & $-19.3902\pm0.0079$  \\
\rule{0pt}{3ex} 
Model I & $71.14^{+0.70}_{-0.68}$ & $0.282\pm0.004$ & $0.015\pm0.005$ & $...$ & $-19.3304\pm0.0194$ \\
\rule{0pt}{3ex} 
Model II & $69.46\pm0.32$ & $0.294\pm0.003$ & $0.044\pm0.016$ & $...$ & $-19.3776\pm0.0095$ \\
\rule{0pt}{3ex}
Model III & $69.35\pm0.31$ & $0.295\pm0.003$ & $0.061^{+0.018}_{-0.023}$ & unconstrained & $-19.3805\pm0.0093$ \\
\\[0.1mm]
\hline
\end{tabular}
\caption{Median values and their associated uncertainties for the inferred parameters from the MCMC parameter inference procedure for $\Lambda$CDM, Model I, Model II and Model III for three dataset combinations. We only report the $95\%$ upper limits on the inverse of the sign-switching scale $\alpha$ for combinations I and II. The transition-sharpness parameter for Model III is weakly constrained.}
\label{tab:med1sig}
\end{table*}

In this section, we will confront the three sign-switching dark energy models induced by matter-gravity coupling introduced in the previous section with late-time cosmological data. Model I and Model II are the simplest one-parameter models one can construct in this framework as there is only one additional parameter that signifies the sign-switching scale. This is somewhat disadvantageous as one does not have enough freedom to control the shape of the expansion history or the sharpness of the transition through these models. On the other hand, Model III contains an additional parameter that controls the sharpness of the transition. In our parameter inference procedure, we investigate which of these parameters can be sufficiently constrained using late-time data.   

In the parameter inference procedure, we reparameterize the sign-switching scale as $\alpha=1/\xi$, since all three models recover the $\Lambda$CDM limit as $\xi\rightarrow\infty$ (equivalently, $\alpha\rightarrow0$). Using $\xi$ directly as an inference parameter would result in a long posterior tail extending towards increasingly large values, potentially reducing the efficiency of parameter estimation and making the constraint on the transition scale more difficult to characterize. The inverse parametrization, $\alpha$, provides a more convenient representation of the $\Lambda$CDM limit and facilitates efficient exploration of the parameter space. Therefore, the parameters we consider for Models I and II are $\{ H_0, \ \Omega_m, \ \alpha \}$ and those for Model III are $\{ H_0, \ \Omega_m, \ \alpha, \ p\}$. Additionally, for the calibrated supernova sample (see below for the datasets considered), we treat the absolute magnitude $M_B$ as a free nuisance parameter. In the previous section, we have assumed a Universe with pressureless matter and the induced dark energy component for simplicity. In the parameter inference procedure, we also include radiation in addition to pressureless matter. We use the following relation for the present-day radiation density, $ \Omega_r = 2.47 \times 10^{-5}h^{-2}(1 + 0.2271 N_{\rm eff} )$ \cite{WMAP:2008lyn}, where $h = H_0/100$ and $ N_{\rm eff} $ is the effective number of neutrino species, which we set to $3.044$ \cite{Lemos:2023xhs}. In the radiation-inclusive Friedmann equations we assume that the coupling acts on the entire matter-radiation sector, with the standard conserved background densities, i.e. $\varepsilon=\varepsilon_0\chi_0(\Omega_ma^{-3}+\Omega_ra^{-4})$. In the formulas of Sec.~\ref{sec3}, the replacement $\Omega_m(1+z)^3\to\Omega_m(1+z)^3+\Omega_r(1+z)^4$ is then made consistently, including the normalization at $z=0$. In particular, for Model I, the matter-gravity coupling modifies the expansion rate even during the radiation-dominated epoch.

We perform parameter inference for the selected models using the publicly available Python package \texttt{emcee} \cite{Foreman-Mackey:2012any}, which implements the Markov chain Monte Carlo (MCMC) sampling procedure. The convergence of the chains is assessed using the Gelman–Rubin convergence statistic, $\hat{R}$ \cite{Gelman:1992zz}. We consider the chains to have converged when $\hat{R}-1<0.01$. We use uniform priors on our parameters as listed in Tab.~\ref{tab:prior}.

The datasets and combinations we use in our parameter estimation procedure are described below.

\subsection{Datasets}

\begin{table}[]
\begin{tabular}{wl{3cm}wc{1.5cm}wc{1.5cm}wc{1.5cm}}
\hline
Model/Dataset & $\chi^2_{\rm tot}$ & $\Delta$AIC & $\Delta$BIC \\\hline \hline 
\rule{0pt}{3ex}
\textbf{CC + BAO + CMB + PP } &  &  &  \\
\rule{0pt}{3ex} 
$\Lambda$CDM & $1436.71$ & $...$ & $...$ \\
\rule{0pt}{3ex} 
Model I & $1436.16$ & $1.46$ & $6.84$ \\
\rule{0pt}{3ex} 
Model II & $1434.80$ & $0.1$ & $5.48$ \\
\rule{0pt}{3ex}
Model III & $1434.60$ & $1.9$ & $12.67$ \\
\\[0.1mm]
\hline
\rule{0pt}{3ex} 
\textbf{CC + BAO + CMB + DD } &  &  &  \\
\rule{0pt}{3ex} 
$\Lambda$CDM & $1665.11$ & $...$ & $...$ \\
\rule{0pt}{3ex} 
Model I & $1664.71$ & $1.6$ & $7.13$ \\
\rule{0pt}{3ex} 
Model II & $1663.21$ & $0.1$ & $5.62$ \\
\rule{0pt}{3ex}
Model III & $1662.96$ & $1.85$ & $12.9$ \\
\\[0.1mm]
\hline
\rule{0pt}{3ex} 
\textbf{CC + BAO + CMB + SH0ES } &  &  &  \\
\rule{0pt}{3ex} 
$\Lambda$CDM & $1499.78$ & $9.77$ & $4.34$ \\
\rule{0pt}{3ex} 
Model I & $1488.01$ & $...$ & $...$ \\
\rule{0pt}{3ex} 
Model II & $1494.44$ & $6.43$ & $6.43$ \\
\rule{0pt}{3ex}
Model III & $1494.39$ & $8.38$ & $13.82$ \\
\\[0.1mm]
\hline
\end{tabular}
\caption{Total $\chi^2$ contributions and differences in information criteria relative to the minimum within each dataset combination.} 
\label{tab:IC}
\end{table}

\begin{itemize}
    \item {\bf Cosmic Chronometers (CC):} The first dataset measures the expansion history, i.e., the Hubble parameter $H(z)$, obtained from cosmic chronometers. These measurements are based on the differential age evolution of massive, passively evolving early-type galaxies \cite{Jimenez:2001gg,Borghi:2021rft}. We use 15 measurements, selected from more than 30 data points compiled in \cite{Moresco:2012by,Moresco:2015cya,Moresco:2016mzx}, covering the redshift interval $z\in[0.1791,1.965]$. Our selection is restricted to measurements for which the full covariance matrix, including its non-diagonal elements and systematic contributions, is available \cite{Moresco:2018xdr,Moresco:2020fbm}. Since the selected measurements are among the most precise and reliable in the compilation, the exclusion of the remaining data points is not expected to significantly affect our results. We refer to this dataset as CC.
    
    \item {\bf Baryon Acoustic Oscillations (BAO):} We incorporate the latest BAO measurements from DESI DR2 \cite{DESI:2025zgx}, which probe the clustering of galaxies, quasars, and Lyman-$\alpha$ tracers. The measurements provide constraints on the transverse comoving distance $D_M$, Hubble distance $D_H$, and volume-averaged distance $D_V$, in the combinations $D_M/r_d$, $D_H/r_d$, and $D_V/r_d$, respectively, the comoving sound horizon at the baryon drag epoch \cite{DESI:2024mwx,DESI:2019jxc,DESI:2025zgx,Moon:2023jgl}. These distances are defined in the following way
    \begin{align}
    &D_M = \frac{c}{H_0}\int_0^z\frac{dz'}{H(z')/H_0}, \\
    &D_H = \frac{c}{H(z)}, \\
    &D_V = (zD_M^2D_H)^{1/3},
    \end{align}
    where we have restored the speed of light $c$. The comoving sound horizon at the drag epoch is defined as 
    \begin{align}
    r_d = \int_{z_d}^\infty\frac{c_s(z)}{H(z)}dz,    
    \end{align}
    where $c_s(z)$ and $z_d$ are the speed of sound and the redshift at the drag epoch, respectively. Note that we have assumed a flat Universe in the above equations. This dataset comprises 13 measurements spanning the redshift range $z\in[0.1,4.16]$, obtained from the clustering analyses of bright galaxy samples (BGS), luminous red galaxy (LRG) samples, emission line galaxy (ELG) samples, the combined LRG and ELG samples, quasars, and Lyman-$\alpha$ tracers. The measurements are summarized in Table IV of \cite{DESI:2025zgx}. In the parameter estimation procedure, the sound horizon is evaluated using model-dependent expansion rates in the integral above and we use the Hu-Sugiyama fitting formula for the drag redshift \cite{Hu:1995en} (see also Ref.\cite{EisensteinHu1998} for a slightly different prescription).
    We refer to this dataset as BAO. For a complementary compilation of angular BAO measurements, see Ref.~\cite{Sabogal:2025qhz}.
     
    \item {\bf Type Ia Supernova Compilations (SN):} We first consider two independent and uncalibrated Type Ia supernova compilations. The first is the Pantheon+ (PP) dataset, comprising 1701 light-curve measurements of 1550 uncalibrated SNe Ia over the full redshift range $z\in[0.001,2.26]$ \cite{Scolnic:2021amr}. In our baseline analysis, we do not incorporate the SH0ES calibration of this sample. We refer to this dataset as PP.
    
    The second dataset is the DES-Dovekie (DD) compilation, which provides a high-precision reanalysis of the Dark Energy Survey five-year supernova sample (DES-5YSN). It consists of 1820 SNe Ia spanning the redshift interval $z\in[0.02,1.13]$ \cite{DES:2025sig}. Through an improved treatment of host-galaxy dust extinction and survey-related systematic uncertainties, DES-Dovekie offers an independent and robust probe of the late-time expansion history. We refer to the DES-Dovekie dataset as DD. 

    We construct Gaussian likelihoods using the observed apparent magnitudes, theoretical distance moduli and the respective full statistical and systematic covariance matrices, retaining supernovae with $z>0.01$. For both of these compilations, we analytically marginalize over the absolute magnitude, $M_B$, following the procedure described in \cite{Bridle:2001zv,Scovacricchi:2015ely,Caroli:2021mjg}, such that the supernova data constrain the relative distance–redshift relation rather than the absolute expansion scale.

    To incorporate the local distance-ladder calibration, we use the Pantheon+SH0ES compilation \blue{\cite{Brout2022}}. We retain all 77 light curves identified as Cepheid-calibrator supernovae, together with the non-calibrator supernovae satisfying $z_{\rm HD}>0.01$, where $z_{\rm HD}$ is the Hubble diagram redshift. This selection gives a sample of 1657 light curves, comprising 77 calibrator and 1580 Hubble-flow light curves.

    Unlike the uncalibrated PP and DD analyses, in which the absolute magnitude of Type Ia supernovae is analytically marginalized over, we explicitly incorporate the Cepheid distance information and sample the absolute magnitude $M_B$ jointly with the other cosmological parameters. We construct the residual vector as
    \begin{widetext}
        \begin{align}
        \Delta_i =
        \begin{cases}
        m_{B,i}^{\rm corr}-M_B-\mu_i^{\rm Ceph},
        & i\in\text{Cepheid calibrators},\\[2mm]
        m_{B,i}^{\rm corr}-M_B-\mu_{\rm th}(z_{{\rm HD},i},z_{{\rm HEL},i}),
        & i\in\text{Hubble-flow supernovae},
        \end{cases}
        \end{align}
    \end{widetext}
    where $m_{B,i}^{\rm corr}$ denotes the corrected apparent magnitude and $\mu_i^{\rm Ceph}$ is the measured Cepheid distance modulus of the host galaxy, and $z_{\rm HEL}$ is the heliocentric redshift. For the Hubble-flow supernovae, the theoretical distance modulus is calculated with
    \begin{align}
    \mu_{\rm th}=5\log_{10}\left[
    \frac{(1+z_{\rm HEL})D_M(z_{\rm HD})}{\mathrm{Mpc}}
    \right]+25, 
    \end{align}
    where $D_M$ is the comoving distance. The likelihood is then evaluated using the full covariance matrix and the chi-squared statistic is given by
    \begin{align}
    \chi^2_{\rm SH0ES}
    =\boldsymbol{\Delta}^{T}C_{\rm SH0ES}^{-1}\boldsymbol{\Delta}.
    \end{align}
    We refer to this implementation as SH0ES.

    \item {\bf Cosmic Microwave Background (CMB):} As the fourth dataset, we use a compressed CMB likelihood in the form of correlated Gaussian priors on the parameters $\{\theta_*, \ \omega_b, \ \omega_{bc} \}$. $\theta_* = r_*/D_M(z_*)$ is the angular scale of acoustic fluctuations, where $r_*$ and $D_M(z_*)$ are the comoving sound horizon at recombination and the transverse comoving distance to the same redshift, respectively. The other two parameters $\omega_b$ and $\omega_{bc}$ are the physical baryon and combined baryon plus cold dark matter densities, respectively: $\omega_b=\Omega_b h^2$ and $\omega_{bc}=(\Omega_b+\Omega_c)h^2$. These priors compress the full CMB likelihood into a high-redshift calibration point for low-redshift probes like BAO. Their derivation, however, assumes standard early-Universe physics. A caveat is worth keeping in mind: insensitivity to late-time dark energy does not imply insensitivity to modifications of gravity during recombination. 
    The correlations between these parameters are determined from a set of early Universe results based on the \texttt{CamSpec} likelihood \cite{Lemos:2023xhs}. The numerical details of this implementation and the corresponding covariance matrix can be found in Appendix A of \cite{DESI:2025zgx}. We refer to this dataset as CMB.    
\end{itemize}

In our analysis, we use three dataset combinations 
\begin{itemize}
    \item {\bf Combination I:} CC + BAO + CMB + PP
    \item {\bf Combination II:} CC + BAO + CMB + DD. 
    \item {\bf Combination III:} CC + BAO + CMB + SH0ES 
\end{itemize}
The posterior constraints are obtained using the total log-likelihood for the three dataset combinations mentioned above, i.e.
\begin{align}
    -2\log \mathcal{L}_{\rm tot, I} &= \chi^2_{\rm CC}+\chi^2_{\rm CMB}+\chi^2_{\rm BAO}+\chi^2_{\rm PP}, \\
    -2\log \mathcal{L}_{\rm tot, II} &= \chi^2_{\rm CC}+\chi^2_{\rm CMB}+\chi^2_{\rm BAO}+\chi^2_{\rm DD}, \\
    -2\log \mathcal{L}_{\rm tot, III} &= \chi^2_{\rm CC}+\chi^2_{\rm CMB}+\chi^2_{\rm BAO}+\chi^2_{\rm SH0ES},
\end{align}
for Combinations I, II and III, respectively. The first two combinations will provide us with calibration-independent constraints on the model parameters, while the third combination will help us explore the calibration effects. We compute one- and two-dimensional posterior probability distributions from the MCMC samples along with the median and associated statistical uncertainty for each parameter. We compare the performance of all three models with respect to the flat $\Lambda$CDM model by calculating Akaike and Bayesian Information Criteria (AIC \& BIC) \cite{Akaike:1974vps,Schwarz:1978tpv,Trotta:2008qt}. They are defined as
\begin{align}
    &{\rm AIC} = -2\log\mathcal{L}_{\rm tot} + 2k, \\
    &{\rm BIC} = -2\log\mathcal{L}_{\rm tot} + k\log N.
\end{align}
Here $k$ is the number of fitted parameters for each model, and the likelihood in the information criteria is evaluated at its maximum and $N$ is the total number of data points. We assess the model preference by calculating the difference in information criteria ($\Delta$IC) defined as
\begin{align}
    \Delta {\rm IC} = {\rm IC}_{model} - {\rm IC}_{min}.
\end{align}
In general, a model is said to be preferred if it has a lower value of $\Delta$IC. A model with $\Delta {\rm IC} < 2$ is said to have strong support, $ 2 < \Delta {\rm IC} < 7$ indicates weak support, and models with
$\Delta {\rm IC} > 10$ are usually disfavored.

\subsection{Results}

\begin{figure*}[]
   \begin{center}
        \includegraphics[width=8.5cm]{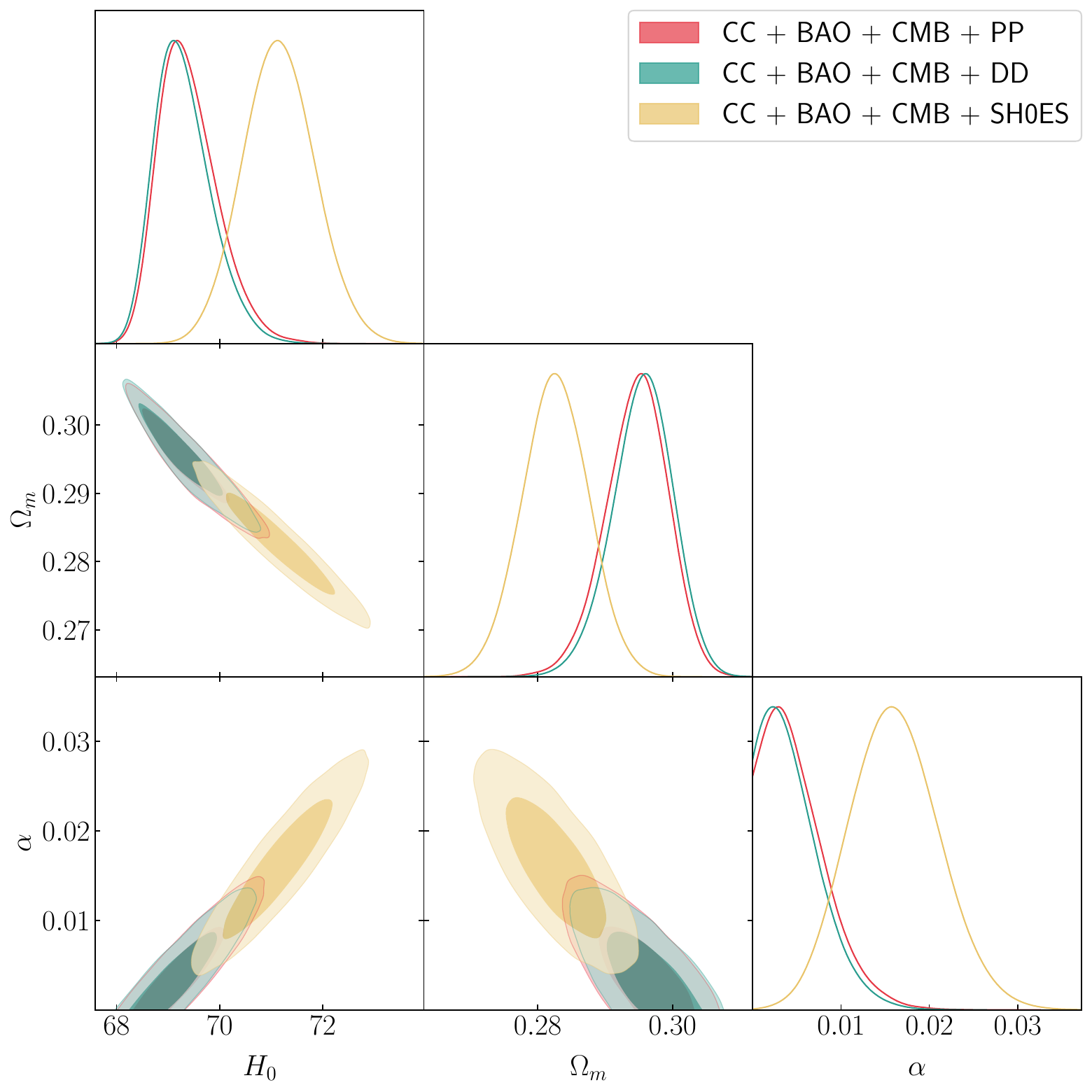}
        \includegraphics[width=8.5cm]{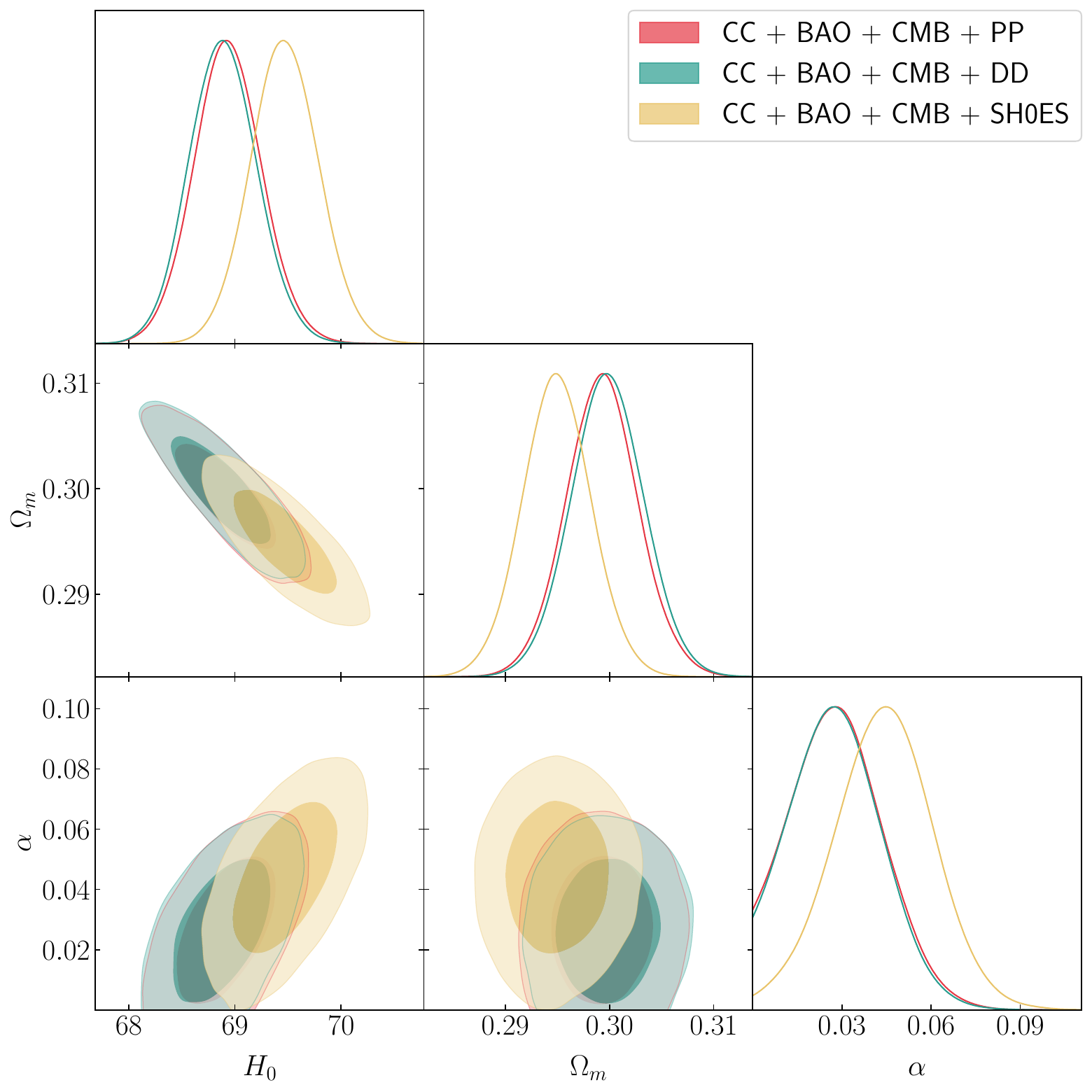}
  \end{center}
    \caption{One-dimensional posterior probability distributions and two-dimensional 68\% and 95\% credible contours for the free parameters \{$H_0$, $\Omega_m$, $\alpha$\} of Model I (left panel) and Model II (right panel), as inferred from the three dataset combinations. }\label{fig-model12}
\end{figure*}

\begin{figure*}[]
   \begin{center}
        \includegraphics[width=8.5cm]{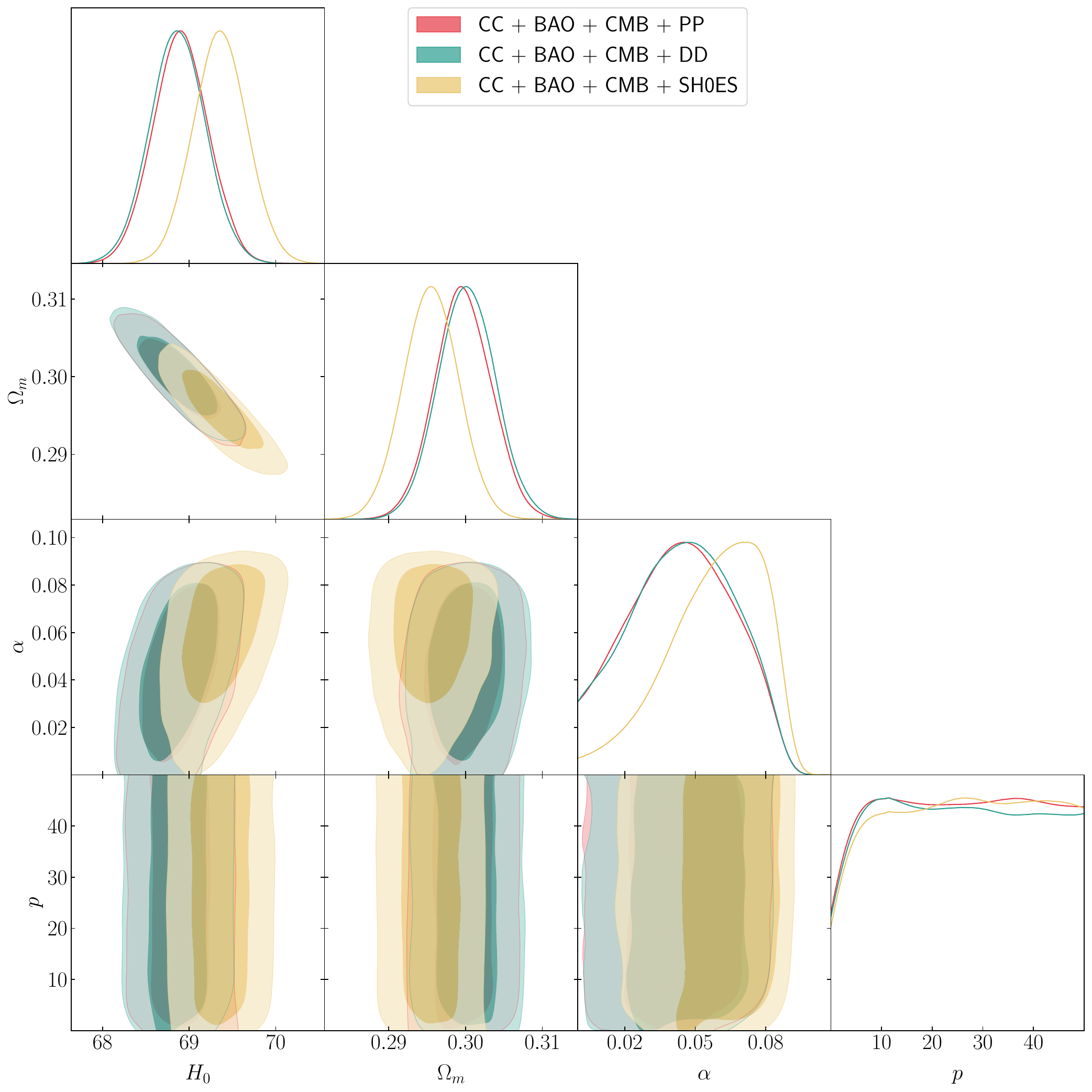}
  \end{center}
    \caption{One-dimensional posterior probability distributions and two-dimensional 68\% and 95\% credible contours for the free parameters \{$H_0$, $\Omega_m$, $\alpha$, $p$\} of Model III as inferred from the three dataset combinations.  }\label{fig-model3}
\end{figure*}

In this subsection, we will discuss the results of the parameter estimation procedure. In Tab.~\ref{tab:med1sig}, we present the median and $1\sigma$ uncertainty bounds on the model parameters of the baseline $\Lambda$CDM model and Models I, II and III as inferred from the three dataset combinations described above. In Figs.~\ref{fig-model12} and \ref{fig-model3}, we show the one-dimensional posterior probability distributions and two-dimensional $68\%$ and $95\%$ credible contours for the free parameters of the models for all three dataset combinations. 

The three sign-switching models are constrained first using combinations I (CC+BAO+CMB+PP) and II (CC+BAO+CMB+DD), where PP denotes the uncalibrated Pantheon+ compilation and DD denotes DES-Dovekie. The results obtained from these two combinations are remarkably consistent. In particular, the inferred Hubble parameter remains within $68.6\lesssim H_0\lesssim69.3\ {\rm km/s/Mpc}$ across the different models, with the matter density similarly constrained around $\Omega_m\simeq0.29$--$0.30$. For Models I, II and III, the parameter $\alpha$ is constrained primarily through $95\%$ upper bounds (and hence lower bounds on the sign-switching scale $\xi$ or redshift $z_{\dagger}$), with the precise limits for each supernova combination listed in Tab.~\ref{tab:med1sig}. These results indicate that the uncalibrated supernova data do not require a strict departure from the $\Lambda$CDM limit, $\alpha\rightarrow0$. Furthermore, the close agreement between the PP and DD-based constraints demonstrates that the inferred background cosmological parameters are relatively insensitive to the choice of uncalibrated supernova compilation. Also note that the transition-sharpness parameter $p$ in Model III remains weakly constrained by these datasets.

We then investigate the effect of absolute distance calibration by replacing the uncalibrated Pantheon+ and DES-Dovekie likelihoods with the Cepheid-calibrated Pantheon+SH0ES likelihood (+SH0ES). This introduces a substantial difference in the constraints obtained for the three models. While $\Lambda$CDM produces $H_0=69.05\pm0.26\ {\rm km/s/Mpc}$, Model I yields $H_0=71.14^{+0.70}_{-0.68}\ {\rm km/s/Mpc}$, accompanied by a lower value of the matter density, $\Omega_m=0.282\pm0.004$. On the other hand, Models II and III give $H_0=69.46\pm0.32$ and $69.35\pm0.31\ {\rm km/s/Mpc}$, respectively, representing marginal increases but remaining much closer to the $\Lambda$CDM value. Interestingly, the calibrated combination also leads to preferred non-zero values of $\alpha$, the inverse of the sign-switching scale, in all three models. We recover $\alpha=0.015\pm0.005$, $0.044\pm0.016$ and $0.061^{+0.018}_{-0.023}$ for Models I, II and III, respectively. The response to the absolute calibration is therefore strongly dependent on the functional form of the sign-switching dark energy model. In particular, Model I exhibits the largest upward shift in $H_0$, suggesting that its modification of the expansion history provides greater flexibility in accommodating the calibrated supernova distances. Nevertheless, the inferred value remains below the central value obtained from the local distance ladder, and these results may therefore be interpreted as an alleviation of the Hubble tension.

As a complementary analysis, we also constrain Model I using the CC+BAO+SH0ES combination (excluding the CMB data). The resulting constraints are $H_0 = 73.46 \pm 0.95 \ {\rm km/s/Mpc}$, $\Omega_m = 0.301 \pm 0.007$, and $\alpha = 0.017^{+0.018}_{-0.012}$ with $M_B = -19.255\pm0.027$. Compared with the analysis including CMB data, the inferred Hubble constant shifts upwards from approximately $71.14$ to $73.46 \ {\rm km/s/Mpc}$ accompanied by a higher preferred matter density and a substantially broader constraint on the transition scale. Although the central value of $\alpha$ remains comparable to that obtained with CMB, its posterior is considerably less localized. This indicates the role of early-Universe information in constraining the modification. The late-time data combination alone allows for a higher expansion rate, whereas the inclusion of CMB information shifts the joint constraints towards a lower $H_0$ and significantly tightens the bounds on the transition scale.

The model comparison based on the Akaike and Bayesian information criteria further highlights the distinct behavior of the three models. For the combinations with uncalibrated supernovae samples, all three sign-switching models have AIC values slightly larger than, but comparable to, that of $\Lambda$CDM. On the other hand, in terms of BIC, all three sign-switching models are effectively disfavored, indicating that their improvements in likelihood do not compensate for the additional parameter penalties. The situation changes considerably when the SH0ES calibration is included. In this case, Model I has a considerably lower $\chi^2$ and is distinctly favored over $\Lambda$CDM and the other two models, although the preference is more pronounced according to AIC than BIC. Model II improves on $\Lambda$CDM according to AIC, but not according to BIC, and neither criterion favors it over Model I. Model III is not favored overall and the weak observational constraint on the additional sharpness parameter $p$ is consistent with the substantial complexity penalty reflected in its BIC.

The improved fit obtained in Model I can be understood in terms of the modified evolution of the effective gravitational coupling and the resulting expansion history as plotted in the left and right panels of Fig.~\ref{fig-model1a}. The effective gravitational coupling becomes slightly stronger than its present-day value at higher redshifts, and this is accompanied by an enhancement of the Hubble rate relative to that of the $\Lambda$CDM model. This modifies the integrated luminosity-distance relation and provides additional freedom to accommodate the absolute distance calibration from Cepheid-host supernovae. At the same time, the changes in the early expansion history affect the sound horizon and comoving distance to recombination, with their combined effect allowing the model to retain good agreement with the compressed CMB constraints. 
Note that, for Model I, at the median parameters inferred with the calibrated combination, the high-density limit of the running gravitational coupling is $G(\varepsilon\to\infty)/G_N=1+\pi\Lambda_0/\xi\simeq1.034$. This is compatible with the BBN constraint $G_{\rm BBN}/G_N=0.99^{+0.06}_{-0.05}$ at $95.4\%$ confidence level, obtained by Alvey et al. using primordial element abundances combined with a conservative CMB-informed baryon-density constraint \cite{Alvey:2019ctk}. This should be taken as an indicative consistency check on the early expansion rate, instead of a model-specific BBN likelihood or a constraint on local gravitational experiments.
The same improvement is not seen in Models II and III, as the Hubble rate in these cases dips below the $\Lambda$CDM value at intermediate redshifts before again approaching the $\Lambda$CDM rate at high redshifts. 

Since the energy dependence of the coupling modifies the expansion rate in the early Universe, it can affect the standard fitting formulae for the recombination and baryon-drag epochs, as well as the interpretation of the compressed CMB priors. Even a percent-level change in the early expansion rate can matter at current precision. In particular, the numerical preference for Model I should be regarded as conditional on these approximations and on the use of standard supernova calibration. A detailed, self-consistent investigation of the resulting effects on both the background evolution and cosmological perturbations is beyond the scope of the present work.

\section{Discussion: When Does Dark Energy Really Switch Sign?} \label{sec5}

The question of what it means for dark energy to switch sign is reminiscent of a old debate dating back to 1918, when Schr\"odinger proposed transferring the cosmological term to the matter side of Einstein's field equations and entertained the possibility that it need not be constant. Einstein acknowledged the equivalence of the two formulations for a constant $\Lambda$, but he regarded the possibility of its variability as too speculative \cite{1211.6338}. The physical interpretation of the cosmological constant also has philosophical implications, notably for the debate concerning the ontological status of spacetime \cite{Baker2005}. More than a century later, in theories with a running gravitational coupling, this question acquires a new and puzzling dimension: even the sign of the cosmological term need not agree with that of the dark energy density reconstructed within the effective general relativity description.

We have constructed a class of sign-switching dark energy models that stem from non-trivial matter-gravity coupling as described by the Markov--Mukhanov framework. The sign-switching mechanism in these models can be understood as an emergent phenomenon originating from modifications to the matter-gravity coupling at intermediate scales. Two of these models can be characterized by a single parameter, namely the sign-switching scale, and the difference between them arises from prescribing the sign change in different terms of the Friedmann equation, resulting in distinct couplings and expansion histories. 
For Model III, we introduce an additional parameter governing the sharpness of the transition.

The distinction between the models raises an important question: \emph{what does it mean observationally for dark energy to switch sign?} Within the Markov--Mukhanov construction, the running cosmological term and gravitational coupling are defined by the action and its field equations. Nevertheless, a background measurement of $H(z)$ constrains their combined contribution $G(\varepsilon)\varepsilon+\Lambda(\varepsilon)/(8\pi)$, rather than either function independently. Equivalently, an observer adopting constant-$G_N$ GR and a specified conserved matter and radiation density would infer $\rho_{\rm DE}^{\rm GR}=3H^2/(8\pi G_N)-\varepsilon$. More generally, using $F(\varepsilon)=\varepsilon\chi(\varepsilon)
=\varepsilon+\rho_{\rm DE}^{\rm GR}$, the two quantities
are related by
\begin{align}
\frac{\Lambda_{\rm MM}}{8\pi G_N}
=\rho_{\rm DE}^{\rm GR}
-\varepsilon\frac{d\rho_{\rm DE}^{\rm GR}}{d\varepsilon},
\end{align}
where the notation $\Lambda_{\rm MM}$ is used here to emphasize
that it is the running cosmological term $\Lambda(\varepsilon)$ as originally defined in the Markov--Mukhanov framework.
The derivative term makes it clear that neither
the sign nor the zero-crossing redshift of the running
cosmological term necessarily coincides with that of the
GR-reconstructed dark energy density. This distinction
is a generic feature of the Markov--Mukhanov framework,
rather than a consequence of the specific functional
forms adopted in our models.

In fact, at a simple zero of the reconstructed dark energy density at finite positive $\varepsilon$,
\begin{equation}
\left.\frac{\Lambda_{\rm MM}}{8\pi G_N}
\right|_{\rho_{\rm DE}^{\rm GR}=0}
=-\varepsilon\frac{d\rho_{\rm DE}^{\rm GR}}{d\varepsilon}
\neq 0.
\end{equation}
Therefore two zero crossings cannot coincide if the reconstructed density has a nonzero slope at its zero.

For Model I, the density $\rho_{\rm DE}^{\rm GR}$ density never changes sign, despite the zero of $\Lambda_{\rm I}$, whereas for Models II and III it does. The same background can be described using either decomposition of a given model, so the sign of a separately assigned term is not a decomposition-independent observable (see also the dark degeneracy discussed in Ref.~\cite{Kunz2009}). This observation provides a concrete example of the more general conceptual difficulties in distinguishing dark energy from modified gravity, and in maintaining a sharp dichotomy between spacetime and matter \cite{Koberinski2023,Ferreiro2026}. The sign change of a reconstructed density is meaningful only relative to the specified gravitational theory and matter-density subtraction. None of these sign changes implies a change of sign of the total effective density or an actual transition between maximally symmetric vacua.

A related observation was made in Ref.~\cite{Sahni2014}, where a positive cosmological constant can be dynamically screened in modified gravity, giving rise to a sign change in the effective dark energy density reconstructed within GR. In this sense, our Model I illustrates the converse possibility: a sign-changing cosmological term whose associated GR-reconstructed dark energy density remains positive
throughout the cosmological evolution. The distinction is particularly pertinent to recent model-agnostic reconstructions of the expansion history that suggest a sign-changing dark energy density upon
assuming GR \cite{Akarsu2026reconstruction}. In that work, the authors have also stated that the inferred zero-crossing redshift depends on the assumed matter density and the reconstruction procedure. Nevertheless,
their sign change remains robust within their adopted GR-based reconstruction, despite the fact that its precise redshift depends on the assumptions. On the other hand, our result goes one step further: whether a particular contribution switches sign at all can depend on the decomposition of the field equations, even with an exactly specified expansion history and matter density.

Of course, this is not to say that Models I--III are observationally degenerate with one another: their different functions $F(\varepsilon)$ lead to different background histories. In Model I the enhancement of the high-density expansion rate due to the running gravitational coupling is particularly important, whereas Models II and III approach the standard high-density expansion rate and mainly modify the intermediate-redshift background. The better performance of Model I in the calibrated analysis still cannot be interpreted as an evidence for negative dark-energy density in the past, or as isolating the effect of the sign change from that of varying-$G$. What we \emph{can} conclude is that the data favor a particular joint modification, conditional on our modeling assumptions. To discriminate the underlying mechanisms beyond background kinematics, one would need independent information on the matter density and gravitational physics, e.g., growth of structure, lensing, and the CMB anisotropies, calculated consistently from the respective perturbation equations. Such observables could distinguish physically different theories with similar $H(z)$, but even that cannot distinguish algebraically equivalent descriptions of the very same theory. 

In this work we confront these phenomenological models with late-time cosmological data in order to draw constraints on the model parameters through an MCMC procedure. We see that the constraints obtained from the uncalibrated Pantheon+ and DES-Dovekie supernova samples are broadly consistent with the $\Lambda$CDM limit, with the transition parameter constrained only by upper bounds. On the other hand, when the SH0ES calibration is included, all three models allow a higher value of the Hubble constant, with Model I showing the most pronounced shift. In this case, the posterior distributions favor non-zero values of the inverse transition scale $\alpha$. We also note that the transition-sharpness parameter in Model III is largely unconstrained by the dataset combinations. Among the three prescriptions considered, Model I provides the most promising phenomenological alleviation of the Hubble tension, although the inferred value of $H_0$ does not fully reconcile the early- and late-Universe determinations. Finally, we emphasize that this analysis is based on background evolution and compressed CMB distance information, with standard fitting prescriptions for recombination. A fully self-consistent assessment of the model's viability therefore requires a treatment of recombination and perturbation evolution in the modified framework, together with a comparison to the full CMB and large-scale-structure observables, which we leave for future work.

\end{document}